\documentclass[11pt]{article}
\usepackage[T1]{fontenc}
\usepackage[utf8]{inputenc}
\usepackage{lmodern,amsmath,amssymb,bm,booktabs,geometry,graphicx}
\usepackage[hidelinks]{hyperref}
\usepackage{indentfirst}
\newcommand{\jump}[1]{\left[#1\right]}
\title{Analytical Spectral Mapping for the EEG Forward Problem in Geometrically Perturbed Multilayer Spherical Head Models}

\author{
Zhihao Liu, Xiran Guo, and Guanghua Liu%
\thanks{Zhihao Liu, Xiran Guo, and Guanghua Liu are with the School of Cyber Science and Engineering, Huazhong University of Science and Technology, Wuhan 430074, China (e-mail: liuzhihao6@hust.edu.cn; guoxiran@hust.edu.cn; guanghualiu@hust.edu.cn).}%
\thanks{Corresponding author: Guanghua Liu.}%
}

\date{}
\begin{document}
\maketitle
% !TeX root = main.tex

\section{Abstract}

Understanding how neural electrical activity gives rise to scalp potentials in anatomically realistic head models is fundamental to the interpretation of electroencephalography (EEG). Although analytical studies of EEG forward propagation have provided valuable insights into this process, they often rely on idealized spherical head models that do not capture the geometric complexity of human head tissues. To investigate how deviations from spherical geometry affect EEG forward propagation, we develop an analytical framework for multilayer spherical head models with geometrically perturbed tissue interfaces. Each tissue layer is assumed to have a homogeneous and isotropic conductivity, while its interfaces are allowed to undergo independent geometric perturbations. By expanding the neural current distribution and scalp potential distribution in their respective basis functions, we represent the linear relationship between their spectral coefficients by a matrix, which we term the spectral mapping matrix. Using first-order perturbation theory, we derive explicit analytical expressions for the entries of this matrix in terms of the layer radii, tissue conductivities, and geometric perturbations of the interfaces. These expressions provide a direct means of analyzing how variations in tissue geometry and conductivity influence the spatial distribution of scalp potentials generated by neural current sources.
\section{Introduction}

Interpreting electroencephalography (EEG) recordings in terms of neural activity requires an understanding of how currents in the brain give rise to potentials on the scalp. The spatial pattern of these potentials depends both on the distribution of neural current sources and on the tissues through which the currents flow. The brain, cerebrospinal fluid, skull, and scalp differ in electrical conductivity, so the shapes and relative positions of their boundaries influence the paths of volume currents. Even for a fixed source distribution, differences in head geometry can therefore alter the scalp potential pattern \cite{VonEllenrieder2006Geometric}. Understanding this dependence is important when interpreting differences between EEG recordings.

Despite the importance of tissue geometry in EEG forward propagation, analytical studies of the EEG forward problem have largely relied on idealized spherical head models \cite{Leweke2018InverseMEG}. Although multilayer spherical models account for differences in electrical conductivity among head tissues, they assume that the tissue interfaces are concentric spherical surfaces. This assumption excludes many geometric features of the human head, such as regional variations in skull thickness and irregularities in tissue boundaries. Consequently, these models cannot fully characterize how variations in tissue geometry influence the relationship between neural current sources and scalp potentials. Extending the analytical description of EEG forward propagation beyond concentric spherical geometries is therefore an important step toward understanding this relationship in anatomically realistic head models.

To account for the geometric complexity of the human head, several
studies have extended the EEG forward problem beyond idealized
spherical geometries. In homogeneous head models, Nolte and Curio
developed an analytical method for calculating scalp potentials when
the head surface deviates from a sphere
\cite{NolteCurio1999Perturbative}. Doschoris et al.\ further
investigated how localized changes in head shape affect scalp
potentials \cite{DoschorisDassiosFragoyiannis2015Sensitivity}.
In multilayer head models, the problem becomes more involved, as
geometric variations can occur at both the scalp surface and the
internal boundaries separating tissues of different conductivities.
To address this complexity, Nolte and Dassios combined analytical
expansions with numerical coefficient estimation to calculate EEG
lead fields in nonspherical multilayer head models
\cite{NolteDassios2005Analytic}, while von Ellenrieder et al.\
quantified the sensitivity of EEG measurements to variations in
tissue boundary positions \cite{VonEllenrieder2006Geometric}.
More recently, Papargiri et al.\ extended the analytical treatment
of geometric perturbations to a three-shell spherical head model,
deriving first-order expressions for the changes in electric
potentials induced by deformations of both the outer surface and
the internal tissue interfaces
\cite{Papargiri2022Geometrical}.

Despite these advances, an important question remains as to how
the geometry and electrical conductivity of individual tissue
layers jointly determine the propagation of neural electrical
activity to the scalp. In a multilayer head model, geometric
variations at different tissue interfaces may influence this
process in different ways, and the effect of each deformation
depends on the conductivity distribution throughout the head.
Understanding these relationships requires a means of
distinguishing the contributions of individual tissue interfaces
and determining how these contributions vary with their geometric
and electrical properties. An explicit analytical expression for
the EEG forward operator in terms of tissue conductivities,
reference interface radii, and interface deformations would allow
these effects to be examined within a unified theoretical framework.

In this work, we develop an analytical framework for the EEG forward problem in geometrically perturbed multilayer spherical head models. We consider a head model consisting of an arbitrary finite number of tissue layers, each with a homogeneous and isotropic electrical conductivity. Taking a concentric multilayer spherical model as the reference configuration, we allow each tissue interface to undergo an independent radial perturbation to account for deviations from spherical geometry. To characterize the relationship between neural sources and scalp potentials, we expand the primary current distribution within the source region and the electric potential distribution on the scalp in their respective basis functions. Owing to the linearity of the EEG forward problem, the expansion coefficients of the scalp potential can be expressed as a linear combination of those of the primary current distribution. We represent this relationship by a matrix, which we refer to as the spectral mapping matrix.

To establish the explicit dependence of the spectral mapping matrix on the physical parameters of the head, we first derive its analytical expression for the concentric multilayer spherical model. We then represent the geometric perturbation of each interface by a spherical harmonic expansion and perform a first-order perturbation analysis of the governing boundary conditions. By combining radial transmission relations with spherical harmonic projections and an auxiliary field formulation, we derive explicit analytical expressions for the entries of the spectral mapping matrix to first order in the geometric perturbations. These expressions depend directly on the electrical conductivities of the tissue layers, the reference radii of the interfaces, and the spherical harmonic coefficients describing their deformations.

The resulting analytical expressions reveal how deviations from spherical geometry modify the propagation of individual spatial components of neural activity. In the concentric spherical model, spherical symmetry ensures that different angular modes propagate independently. Geometric perturbations break this symmetry and can introduce coupling between different spherical harmonic modes, allowing a single source mode to contribute to multiple spatial modes of the scalp potential. Moreover, the first-order formulation separates the contributions of individual tissue interfaces to the spectral mapping matrix, making it possible to examine how the location and spatial structure of each deformation, together with the conductivity distribution of the head, determine the strength of these interactions. The proposed framework thus provides a means of systematically investigating how tissue geometry and electrical conductivity jointly shape the propagation of neural electrical activity to the scalp.
% !TeX root = main.tex

\section{Related Work}

\subsection{Analytical Forward Models for Spherical and Multilayer Head Models}

Analytical solutions of the EEG forward problem have been extensively
investigated using spherical volume conductor models. The spherical
geometry allows the governing equations to be separated into radial and
angular components, making it possible to derive analytical expressions
for the electric potential generated by neural current sources. By
introducing multiple concentric layers, these models can further account
for conductivity differences among the brain, cerebrospinal fluid,
skull, and scalp while preserving spherical symmetry.

Several studies have developed mathematical formulations for the EEG
forward problem in multilayer spherical conductors. In particular, the
three-shell model has been widely used to investigate the effects of
tissue conductivity contrasts on the forward solution and to develop
numerical methods for solving the corresponding inverse problem \cite{FokasHaukMichel2012ThreeShell}.
More recently, Leweke, Michel, and Fokas established vector-valued
integral operator formulations for the spherical multiple-shell model
using the quasi-static Maxwell equations \cite{LewekeMichelFokas2020MultipleShell}. Their formulation
employs vector spherical harmonics to represent the neuronal current
distribution and derives singular-value decompositions of the associated
forward operators. These results provide a mathematical characterization
of the relationship between neuronal currents and external measurements,
including the measurable and unmeasurable components of the source
activity.

The analytical results available for spherical and multilayer spherical
models provide an important foundation for the present study. In
particular, the radial symmetry of these models permits the construction
of reference solutions and facilitates the analysis of the propagation
properties associated with individual harmonic components. In this work,
we use the multilayer spherical model as the reference configuration and
extend its spectral representation to account for geometrical
perturbations of the tissue interfaces.

\subsection{Spectral Representations of EEG Forward Operators}

A spectral representation provides a mathematical description of the
forward propagation process in terms of basis functions defined in the
source and observation spaces. Rather than considering only the electric
potential generated by a particular source configuration, this approach
represents the source distribution and the resulting scalp potential
through their respective basis expansions. The forward operator can then
be expressed through a matrix or an integral operator that maps the
expansion coefficients in the source space to those in the observation
space.

In spherical volume conductor models, spherical harmonics and vector
spherical harmonics provide natural basis systems for representing
scalar potentials and vector-valued neuronal current distributions,
respectively. The orthogonality properties of these functions allow the
angular components of the governing equations to be treated
systematically. Leweke and colleagues employed the Edmonds vector
spherical harmonics to construct an orthonormal representation of the
neuronal current and to derive singular-value decompositions of the EEG
and MEG forward operators \cite{LewekeMichelFokas2020MultipleShell}. Their analysis showed how the
spectral properties of the forward operators determine which components
of the neuronal current can be recovered from external measurements.

The spectral formulation is particularly useful because it separates the
representation of the source activity from the physical propagation
process. The mapping coefficients describe the contribution of
individual source basis functions to the observation basis functions,
while the spectral properties of the resulting operator provide
information about the transmission and observability of different source
components. This perspective is closely related to the approach adopted
in the present study. However, our focus is on obtaining an explicit
analytical expression for the source-to-observation mapping matrix under
geometrically perturbed multilayer head configurations, rather than
primarily investigating the inverse problem or the singular-value
decomposition of the unperturbed forward operator.

\subsection{Geometrical Perturbation Methods for EEG Forward Modeling}

Since realistic head geometries deviate from ideal spherical
configurations, perturbation methods have been developed to investigate
how geometrical variations affect the EEG forward solution. These
methods generally describe a perturbed boundary as a deformation of a
reference surface and expand the corresponding electric potential or
boundary conditions in terms of a small perturbation parameter.

Nolte and Curio introduced a perturbative analytical approach for the
electric forward problem in realistic volume conductors \cite{NolteCurio1999Perturbative}. By
representing deviations from a spherical geometry through spherical
harmonic expansions, they developed an analytical procedure for
evaluating the effects of geometric perturbations on the forward
solution. Their work established an important theoretical basis for
studying non-spherical volume conductors through perturbation methods.

Doschoris, Dassios, and Fragoyiannis further investigated the
sensitivity of the EEG forward solution to head shape variations
\cite{DoschorisDassiosFragoyiannis2015Sensitivity}. Their approach considered a homogeneous spherical conductor
with localized surface deformations and introduced an explicit
perturbation parameter to quantify the effects of geometric changes. The
first-order correction was used to evaluate how the magnitude and
location of surface deformations influence the resulting scalp
potentials.

More recently, Papargiri and colleagues extended geometrical
perturbation analysis to a three-shell spherical model \cite{Papargiri2022Geometrical}. Their
formulation considers perturbations of both the exterior boundary and
the internal interfaces between tissue compartments, thereby accounting
for the layered structure of the head. The study derives first-order
corrections to the forward electric potential under these geometric
variations and demonstrates the applicability of perturbation methods to
multilayer volume conductors.

These studies have established analytical methods for evaluating the
influence of geometric perturbations on EEG forward solutions. In
particular, they demonstrate that perturbation techniques can be applied
to both homogeneous and multilayer spherical models. The present study
builds on this theoretical foundation but considers the propagation
process from a spectral perspective. Instead of focusing only on the
perturbation of the electric potential for specified source
configurations, we derive the corresponding first-order correction to
the matrix mapping between source and observation basis functions.

\subsection{Analytical and Numerical Approaches for Realistic Head Models}

Beyond ideal spherical geometries, realistic head models have been
investigated using both analytical approximations and numerical methods.
Numerical approaches, particularly the finite element method (FEM) and
boundary element method (BEM), allow complex tissue geometries and
conductivity distributions to be incorporated into EEG forward
calculations. These methods are therefore widely used when the
simplifying assumptions required for analytical solutions are no longer
applicable.

Analytical approximations have also been developed to improve the
treatment of realistic volume conductors. For example, Nolte and Dassios
proposed an analytical expansion of EEG lead fields using spherical
harmonics with multiple expansion points \cite{NolteDassios2005Analytic}. Their approach
corrects analytical approximations of the lead fields and demonstrates
its applicability to a three-shell prolate spheroidal model. This work
illustrates how spherical harmonic expansions can be used to extend
analytical forward modeling beyond ideal spherical geometries.

Although numerical methods can calculate forward solutions for complex
head structures, they generally provide numerical representations of the
propagation process for specified geometries and conductivity
distributions. Analytical representations offer a complementary
advantage by making the dependence of the propagation process on
physical parameters explicit. The present study follows this analytical
perspective and derives a parameter-dependent spectral mapping matrix
for a multilayer spherical model with geometrically perturbed
interfaces. This formulation provides a basis for investigating how
conductivity contrasts and geometric variations modify the
source-to-observation mapping, and can serve as a theoretical reference
for subsequent numerical studies of more realistic head geometries.
% !TeX root = main.tex

\section{Physical Model and Spectral Representation}

\subsection{Physical Model}

We consider a multilayer spherical head model consisting of four tissue
compartments: brain tissue, cerebrospinal fluid (CSF), skull, and scalp.
Each compartment has a homogeneous and isotropic electrical conductivity
\(\sigma_i\), where \(i=1,2,3,4\). The conductivities may differ
between compartments.

In the reference configuration, the interfaces are concentric spherical
surfaces with radii \(R_i\). Independent geometrical perturbations are
introduced at these interfaces:

\[
r_i(\omega)=R_i+\varepsilon f_i(\omega),
\qquad i=1,2,3,4,
\]

where \(\omega=(\theta,\phi)\) denotes the angular
coordinates on the unit sphere, \(f_i(\omega)\) describes the
deformation of the \(i\)-th interface, and \(\varepsilon\) is a
small perturbation parameter.

The deformation functions may differ between interfaces, allowing the
geometrical variations of individual tissue boundaries to be described
independently. The primary neuronal current distribution is supported
within a spherical source region \(B_a\), of radius \(a\), contained in the
brain compartment. The scalp electric potential is evaluated on the
outermost interface. The propagation process is governed by the
quasi-static electromagnetic field equations and the transmission
conditions at the tissue interfaces.

The model therefore incorporates two physical properties of the head:
conductivity differences between tissue compartments and geometrical
variations of their interfaces.

\begin{figure}[htbp]
    \centering
    \includegraphics[width=0.8\textwidth]{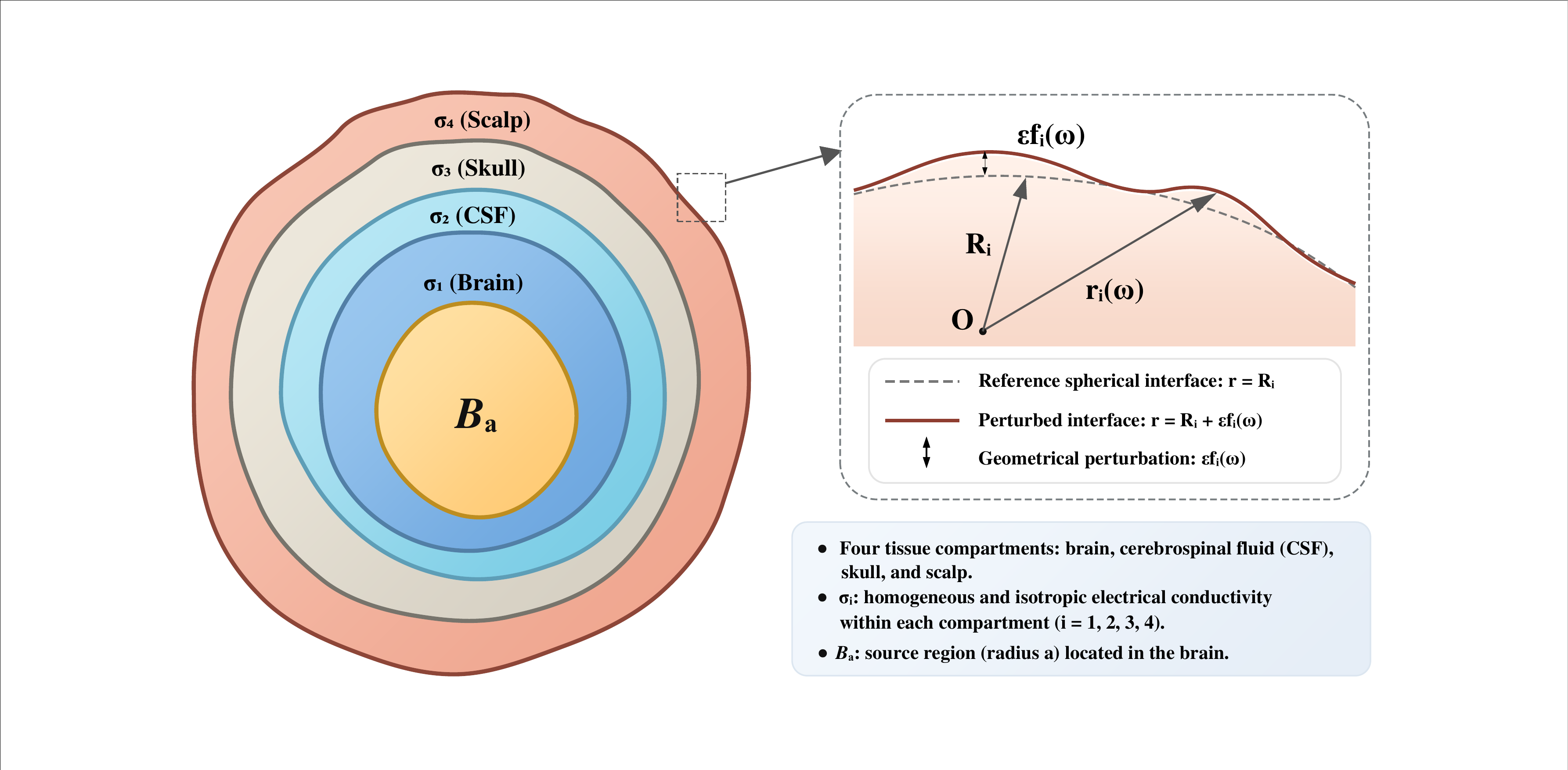}
    \caption{Multilayer spherical head model with independent geometrical
    perturbations at tissue interfaces. The model consists of brain tissue,
    cerebrospinal fluid, skull, and scalp, each characterized by a
    homogeneous and isotropic electrical conductivity. The reference
    interfaces have radii \(R_i\), whereas the perturbed interfaces are
    described by \(r_i(\omega)=R_i+\varepsilon f_i(\omega)\). The
    source region \(B_a\) is located within the brain compartment.}
    \label{fig:multilayer-head-model}
\end{figure}

\subsection{Mathematical Representation of Source and Observation}

The primary current distribution and the scalp electric potential are
represented using their respective basis functions. This representation
formulates the forward propagation process as a mapping between the
expansion coefficients of the source and observation fields.

\subsubsection{Brain Source Basis}

Let \(\mathbf J^P(\mathbf r)\) denote the primary
neuronal current density supported within \(B_a\). The source basis is
constructed using real spherical harmonics and regular solid harmonic
functions.

The real spherical harmonics are denoted by \(Y_{n,j}(\omega)\),
where

\[
n\geq 0,\qquad 1\leq j\leq 2n+1,
\]

and satisfy

\[
\int_{\mathbb S^2}
Y_{n,j}(\omega)Y_{p,q}(\omega)\,\mathrm d\omega
=
\delta_{np}\delta_{jq}.
\]

The corresponding regular solid harmonic functions are

\[
h_{n,j}(\mathbf r)=r^nY_{n,j}(\omega).
\]

The vector-valued source basis functions are constructed by taking their
spatial gradients:

\[
\mathbf g_{n,j}(\mathbf r)
=
\frac{\nabla\left(r^nY_{n,j}(\omega)\right)}
{\sqrt n\,a^{n+1/2}},
\qquad n\geq1.
\]

They form an orthonormal system in \(B_a\):

\[
\int_{B_a}
\mathbf g_{n,j}(\mathbf r)\cdot
\mathbf g_{p,q}(\mathbf r)\,\mathrm dV
=
\delta_{np}\delta_{jq}.
\]

The observable component of the primary current distribution can be
written as

\[
\mathbf J_{\mathrm{obs}}(\mathbf r)
=
\sum_{n=1}^{\infty}\sum_{j=1}^{2n+1}
x_{n,j}\mathbf g_{n,j}(\mathbf r),
\]

where

\[
x_{n,j}
=
\int_{B_a}
\mathbf J^P(\mathbf r)\cdot
\mathbf g_{n,j}(\mathbf r)\,\mathrm dV.
\]

The source coefficient vector is denoted by \(\mathbf x\). This
basis system represents the observable component of the primary current
distribution, rather than the entire vector-valued source space. The
remaining source component is described below.

\subsubsection{Null Space of the Source-to-Observation Mapping}

The source basis functions do not span the entire space of
square-integrable vector fields in \(B_a\). Their orthogonal complement
consists of source distributions that do not generate electric
potentials outside the source region. These distributions are referred
to as silent sources.

Let the source space be

\[
\mathcal H_s=L^2(B_a)^3.
\]

The observable source subspace is the closed span

\[
\mathcal H_{\mathrm{obs}}
=
\overline{\operatorname{span}}
\left\{
\mathbf g_{n,j}:
n\geq1,\ 1\leq j\leq2n+1
\right\}.
\]

The corresponding null space is

\[
\mathcal N=\mathcal H_{\mathrm{obs}}^\perp.
\]

Equivalently,

\[
\mathcal N
=
\left\{
\mathbf J\in L^2(B_a)^3:
\int_{B_a}
\mathbf J(\mathbf r)\cdot
\nabla\left(r^nY_{n,j}(\omega)\right)\,\mathrm dV
=0,\quad
\forall n\geq1,\ j
\right\}.
\]

Any primary current distribution admits the orthogonal decomposition

\[
\mathbf J^P
=
\mathbf J_{\mathrm{obs}}
+
\mathbf J_{\mathrm{silent}},
\]

where

\[
\mathbf J_{\mathrm{obs}}\in\mathcal H_{\mathrm{obs}},
\qquad
\mathbf J_{\mathrm{silent}}\in\mathcal N.
\]

The physical meaning of this decomposition follows from the exterior
potential generated by the primary current. In a homogeneous source
region, the free-space primary potential outside \(B_a\) can be expanded
in spherical harmonics. Its expansion coefficients are proportional to

\[
\int_{B_a}
\mathbf J^P(\mathbf r)\cdot
\nabla\left(r^nY_{n,j}(\omega)\right)\,\mathrm dV.
\]

If the source belongs to \(\mathcal N\), all exterior harmonic
coefficients vanish, and the corresponding primary potential is zero
outside the source region.

For the multilayer model considered here, the source region remains
inside the brain compartment, where the conductivity is homogeneous and
isotropic. Under the assumed source support and transmission conditions,
a source belonging to this null space produces no external electric
potential. This follows from the vanishing exterior field and uniqueness
of the corresponding transmission problem.

Thus, the null space represents source components that cannot be
detected through external electric potential measurements. Under the
assumptions of the present model, it is determined by the source region
and the harmonic-gradient basis, rather than by the geometrical
perturbations of the interfaces. Changing the geometrical shape of the
tissue interfaces therefore does not remove these silent source
components.

The observable and silent source components form the orthogonal
decomposition

\[
L^2(B_a)^3
=
\mathcal H_{\mathrm{obs}}\oplus\mathcal N.
\]

Only the observable component contributes to the scalp electric
potential and is therefore included in the spectral mapping matrix.

\subsubsection{Scalp Observation Basis}

The electric potential on the scalp observation surface is represented
using real spherical harmonics. Let
\(v_\varepsilon(\omega)\) denote the potential expressed
in the angular coordinates associated with the reference spherical
surface.

The observation basis functions are

\[
Y_{p,q}(\omega),\qquad
p\geq1,\quad 1\leq q\leq2p+1.
\]

The scalp potential is expanded as

\[
v_\varepsilon(\omega)
=
\sum_{p=1}^{\infty}
\sum_{q=1}^{2p+1}
y_{\varepsilon,p,q}Y_{p,q}(\omega).
\]

The observation coefficients are

\[
y_{\varepsilon,p,q}
=
\int_{\mathbb S^2}
v_\varepsilon(\omega)Y_{p,q}(\omega)\,\mathrm d\omega.
\]

The index \(p\) denotes the degree of the spherical harmonic, while \(q\)
identifies the corresponding real spherical harmonic within that degree.
The constant spherical harmonic component is excluded because the
electric potential is defined up to an additive constant. This freedom
is fixed by imposing a zero angular mean for the scalp potential.

The observation coefficient vector is denoted by
\(\mathbf y_\varepsilon\). It provides a spectral
representation of the scalp potential.

\begin{figure}[htbp]
    \centering
    \includegraphics[width=0.8\textwidth]{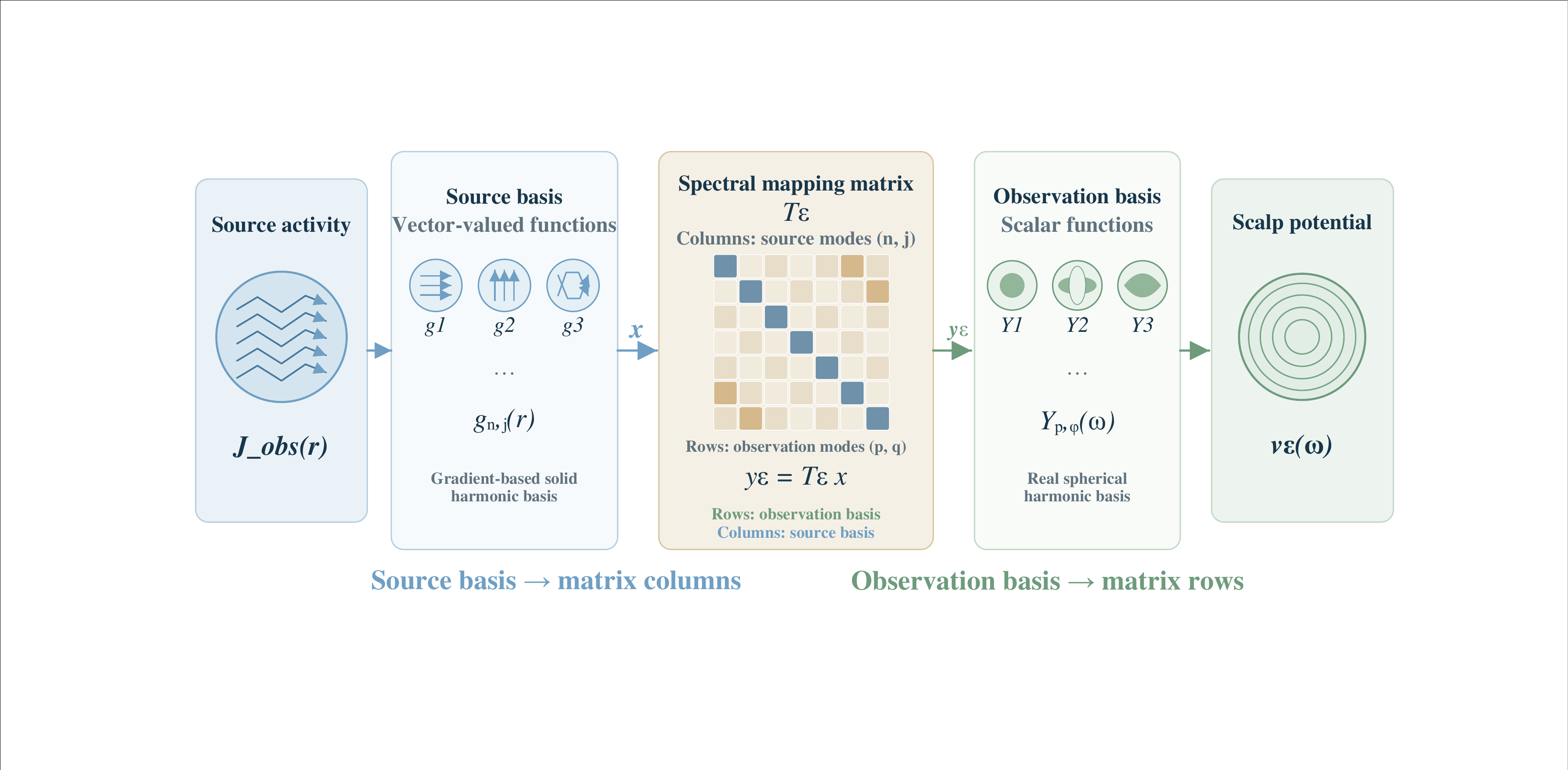}
    \caption{Mathematical representations of neuronal source activity and
    scalp electric potential. Panel (a) illustrates the gradient-based
    vector source basis constructed from regular solid harmonics. Panel (b)
    illustrates the scalar spherical harmonic basis used to represent
    the scalp electric potential.}
    \label{fig:source-observation-bases}
\end{figure}

\subsection{Spectral Mapping Matrix}

Having established the observable source basis and the scalp observation
basis, the forward propagation process can be formulated as a linear
mapping between their expansion coefficients.

Under the quasi-static assumptions and the linear transmission
conditions considered in this study, the scalp observation coefficients
depend linearly on the observable source coefficients:

\[
\mathbf y_\varepsilon
=
\mathbf T_\varepsilon\mathbf x.
\]

where \(\mathbf x\) denotes the coefficient vector of the
observable source component, \(\mathbf y_\varepsilon\)
denotes the scalp observation coefficient vector, and
\(\mathbf T_\varepsilon\) is the spectral mapping matrix.

The matrix elements are indexed by the source and observation basis
functions:

\[
[\mathbf T_\varepsilon]_{(p,q),(n,j)}.
\]

Each element describes the contribution of the source mode
\(\mathbf g_{n,j}\) to the observation mode \(Y_{p,q}\). The
columns correspond to the observable source basis functions, and the
rows correspond to the scalp observation basis functions.

The null-space basis functions are not included in the input coefficient
vector \(\mathbf x\). The spectral mapping matrix therefore acts
exclusively on the observable source subspace
\(\mathcal H_{\mathrm{obs}}\).

Alternatively, if the complete source space is represented by combining
the observable basis and a basis of the null space, the extended mapping
operator has the structure

\[
\widetilde{\mathbf T}_\varepsilon
=
\begin{bmatrix}
\mathbf T_\varepsilon & \mathbf 0
\end{bmatrix}.
\]

The zero block indicates that silent source components do not contribute
to the scalp observation coefficients. Excluding the null-space basis
from the spectral mapping matrix does not imply that the null space is
absent from the physical source space; it means that the matrix is
formulated directly on the observable source subspace.

For the reference concentric spherical configuration, spherical symmetry
leads to a diagonal spectral mapping matrix:

\[
[\mathbf T_0]_{(p,q),(n,j)}
=
\lambda_n\delta_{pn}\delta_{qj},
\]

where \(\lambda_n\) denotes the reference transmission
coefficient associated with source harmonic degree \(n\). This diagonal
structure indicates that different spherical harmonic modes are
independently transmitted in the reference geometry.

When geometrical perturbations are introduced at the tissue interfaces,
this symmetry is generally broken. The resulting spectral mapping matrix
can contain nonzero off-diagonal elements, describing the coupling
between different source and observation modes.

The primary objective of this study is to derive an explicit analytical expression for the perturbed spectral mapping matrix, establishing a quantitative relationship between the electrical conductivities, reference interface radii, geometrical deformation functions, and the propagation of neuronal source information to scalp observations. The detailed derivation is presented in the following chapters.
% !TeX root = main.tex

\section{Overview of the Theoretical Derivation}

This section provides an overview of the theoretical derivation of the
spectral mapping matrix. Rather than presenting the complete
mathematical derivation, we focus on the main ideas and the
relationships between the different steps. The purpose is to provide
readers with a general understanding of the analytical framework before
proceeding to the detailed derivations in the following chapter.

The derivation consists of four main steps. First, we establish the
spectral mapping matrix for a concentric multilayer spherical model,
which serves as the reference configuration. Second, we introduce
geometrical perturbations at the tissue interfaces and derive the
corresponding first-order interface conditions. Third, we project these
conditions onto spherical harmonics to obtain explicit expressions for
the coupling between different source and observation modes. Finally, we
solve the resulting first-order boundary value problem and assemble the
contributions from all interfaces to obtain the perturbed spectral
mapping matrix.

\subsection{Reference Spherical Model}

We begin with a concentric multilayer spherical model, which provides a
mathematically tractable reference configuration. The primary advantage
of this model is its spherical symmetry, which allows the governing
partial differential equation to be separated into independent radial
equations through spherical harmonic expansion.

Specifically, the source current and the scalp potential are represented
using their respective spherical harmonic bases. For each source mode,
the corresponding potential in each tissue compartment is expressed as a
linear combination of two radial functions, \(r^n\) and \(r^{-n-1}\). The
continuity conditions of the potential and the conductivity-weighted
radial derivative at each interface establish linear relationships
between the radial coefficients in adjacent compartments.

These relationships can be represented using \(2\times2\) transfer
matrices. By multiplying the transfer matrices across all interfaces and
imposing the zero-flux condition at the outer boundary, we obtain the
radial response associated with each source mode. Consequently, the
reference spectral mapping matrix takes the diagonal form

\[
\mathbf T_0
=
\operatorname{diag}_{n\geq1}
\left(\lambda_n\mathbf I_{2n+1}\right),
\]

where \(\lambda_n\) is the propagation coefficient associated
with spherical harmonic degree \(n\). This result provides not only the
reference mapping between the source and observation spaces but also the
radial responses at every tissue interface, which will be required in
the subsequent perturbation analysis.

\subsection{First-Order Shape Perturbation}

We next consider deviations from the reference spherical geometry. Each
tissue interface is described by a radial perturbation:

\[
r_{i,\varepsilon}(\boldsymbol\omega)
=
R_i+\varepsilon f_i(\boldsymbol\omega),
\]

where \(f_i\) describes the spatial distribution of the deformation and
\(\varepsilon\) controls its amplitude.

Directly solving the forward problem in the perturbed geometry is
generally difficult. Instead, we use a first-order shape perturbation
approach, in which the potential is expanded at fixed spatial
coordinates:

\[
u_{\varepsilon,i}
=
u_{0,i}+\varepsilon u_{1,i}
+O(\varepsilon^2).
\]

Here, \(u_{0,i}\) is the potential in the reference model, while
\(u_{1,i}\) represents its first-order variation induced by the
geometrical perturbations.

Because the source distribution and the conductivity within each
compartment remain unchanged, the first-order potential satisfies the
homogeneous Laplace equation in every reference compartment:

\[
\Delta u_{1,i}=0.
\]

The main challenge is therefore to determine the interface and boundary
conditions for \(u_{1,i}\).

To achieve this, we expand the original physical conditions on the
moving interfaces. Two geometrical effects must be considered: the
displacement of the interface changes the spatial position at which the
potential and its derivatives are evaluated, while the deformation also
changes the direction of the interface normal. Retaining both effects in
the first-order expansion gives the following nonhomogeneous interface
conditions:

\[
\left[u_1\right]_i=g_i,
\qquad
\left[\sigma\partial_r u_1\right]_i=h_i,
\]

where the jumps are defined as the inner-side value minus the outer-side
value. The two terms on the right-hand side are

\[
g_i
=
-f_i\left(
\frac{1}{\sigma_i}
-
\frac{1}{\sigma_{i+1}}
\right)Q_i,
\]

\[
h_i
=
\frac{\sigma_i-\sigma_{i+1}}{R_i^2}
\operatorname{div}_S
\left(f_i\nabla_S U_i\right).
\]

Here, \(U_i\) and \(Q_i\) denote the reference potential and the
conductivity-weighted radial derivative at the \(i\)-th interface,
respectively.

A similar expansion of the insulating condition at the outer scalp
boundary gives

\[
\sigma_N\partial_r u_{1,N}=h_N,
\]

with

\[
h_N
=
\frac{\sigma_N}{R_N^2}
\operatorname{div}_S
\left(f_N\nabla_S U_N\right).
\]

An important consequence of this procedure is that the original problem
in the perturbed geometry is transformed into a first-order boundary
value problem defined on the reference spherical compartments. All
geometrical perturbations are now represented by known nonhomogeneous
interface and boundary data, which depend on the deformation functions
and the reference potential.

\subsection{Spherical Harmonic Projection of Interface Perturbations}

Although the first-order boundary value problem is now defined on
spherical domains, its nonhomogeneous interface conditions contain
products of geometrical deformation functions and reference potential
modes. These terms introduce coupling between different spherical
harmonic modes.

To obtain an explicit representation of this coupling, we expand each
interface deformation in spherical harmonics:

\[
f_i(\boldsymbol\omega)
=
\sum_{L=0}^{\infty}\sum_{M=1}^{2L+1}
a_{L,M}^{(i)}Y_{L,M}(\boldsymbol\omega).
\]

We then project the nonhomogeneous interface conditions onto the
observation spherical harmonics. This introduces angular integrals
involving three spherical harmonic functions, which can be expressed
through the Gaunt coefficients:

\[
G_{pq,LM,nj}
=
\int_{\mathbb S^2}
Y_{p,q}Y_{L,M}Y_{n,j}\,\mathrm d\omega.
\]

For the potential jump condition, the projection directly produces Gaunt
coefficients. For the conductivity-weighted derivative jump condition,
an additional angular gradient term appears. By applying integration
by parts on the unit sphere and using the eigenvalue equation of spherical
harmonics, this term can also be expressed using Gaunt coefficients and
the factor

\[
\chi_{pnL}
=
\frac{p(p+1)+n(n+1)-L(L+1)}{2}.
\]

As a result, the projected interface data take the forms

\[
g_{p,q}^{(i)}
=
-\left(
\frac{1}{\sigma_i}
-
\frac{1}{\sigma_{i+1}}
\right)
\sum_{L,M,n,j}
a_{L,M}^{(i)}
W_n^{(i)}
G_{pq,LM,nj}x_{n,j},
\]

and

\[
h_{p,q}^{(i)}
=
-\frac{\sigma_i-\sigma_{i+1}}{R_i^2}
\sum_{L,M,n,j}
a_{L,M}^{(i)}
V_n^{(i)}
\chi_{pnL}
G_{pq,LM,nj}x_{n,j}.
\]

Here, \(x_{n,j}\) denotes the coefficient of the source mode, while
\(V_n^{(i)}\) and \(W_n^{(i)}\) are the reference potential and
conductivity-weighted radial derivative responses at the \(i\)-th
interface.

This projection separates the angular coupling from the radial
propagation. The Gaunt coefficients and \(\chi_{pnL}\) describe
how the source mode, geometrical deformation mode, and observation mode
interact, whereas the radial response coefficients describe how the
multilayer structure influences the propagation. This separation makes
it possible to derive an explicit matrix representation of the
geometrical perturbation.

\subsection{First-Order Response and Construction of the Spectral Matrix}

After the angular projection, the first-order boundary value problem can
be solved independently for each output spherical harmonic mode. Since
the first-order potential satisfies the Laplace equation in every
compartment, its radial dependence has the same functional form as that
of the reference potential:

\[
u_{1,i}(r,\boldsymbol\omega)
=
\sum_{p,q}
\left(
C_{p,q}^{(i)}r^p
+
D_{p,q}^{(i)}r^{-p-1}
\right)
Y_{p,q}(\boldsymbol\omega).
\]

Substituting this expansion into the nonhomogeneous interface conditions
gives linear relationships between the radial coefficients of adjacent
compartments. These relationships can be expressed using the same
transfer matrices as those derived for the reference spherical model,
but with additional nonhomogeneous terms determined by \(g_{p,q}^{(i)}\)
and \(h_{p,q}^{(i)}\).

By recursively applying these relationships across all interfaces and
imposing the outer boundary condition, we can determine the first-order
radial coefficients and, consequently, the first-order scalp potential.

Alternatively, we can avoid explicitly solving for the complete
first-order potential by introducing an auxiliary harmonic field for
each observation mode. This auxiliary field satisfies the homogeneous
transmission conditions of the reference model and a prescribed normal
flux at the outer boundary. Applying Green's second identity to the
first-order potential and the auxiliary field, and summing over all
tissue compartments, allows the scalp response to be expressed directly
in terms of the nonhomogeneous interface data.

The resulting expression is

\[
\begin{aligned}
y_{1,p,q}
={}&
\sum_{i=1}^{N-1}
\frac{R_i^2}{R_N^2}
\left(
\widehat V_p^{(i)}h_{p,q}^{(i)}
-
\widehat W_p^{(i)}g_{p,q}^{(i)}
\right)\\
&+
\widehat V_p^{(N)}h_{p,q}^{(N)}.
\end{aligned}
\]

where \(\widehat V_p^{(i)}\) and \(\widehat W_p^{(i)}\)
are the auxiliary potential and its conductivity-weighted radial
derivative at the corresponding interface.

This formulation provides a direct mapping from the interface
perturbations to the first-order scalp observation coefficients, without
requiring the explicit reconstruction of the complete first-order
potential field.

Finally, substituting the projected interface data into this expression
and collecting the coefficients associated with each geometrical
perturbation mode gives the first-order spectral mapping matrix. For an
internal interface (\(i<N\)), its matrix elements are

\[
\begin{aligned}
[\mathbf K_{L,M}^{(i)}]_{(p,q),(n,j)}
={}&-\frac{\sigma_i-\sigma_{i+1}}{R_N^2}
G_{pq,LM,nj}\\
&\times
\left[
\frac{R_i^2}{\sigma_i\sigma_{i+1}}
\widehat W_p^{(i)}W_n^{(i)}
+
\chi_{pnL}\widehat V_p^{(i)}V_n^{(i)}
\right].
\end{aligned}
\]

A corresponding expression can be obtained for the outer scalp boundary.
By summing the contributions from all interfaces and geometrical modes,
we finally obtain

\[
\mathbf T_\varepsilon
=
\mathbf T_0
+
\varepsilon\mathbf T_1
+
O(\varepsilon^2),
\]

where

\[
\mathbf T_1
=
\sum_{i=1}^{N}
\sum_{L,M}
a_{L,M}^{(i)}
\mathbf K_{L,M}^{(i)}.
\]

This expression establishes the analytical relationship between the
geometrical deformations of the tissue interfaces and the resulting
changes in the spectral mapping between the brain source and scalp
observation spaces. In particular, it shows that geometrical
perturbations modify the diagonal spectral structure of the reference
spherical model by introducing coupling between different spherical
harmonic modes.

The detailed mathematical derivations of the reference model,
first-order interface conditions, angular projections, and spectral
mapping matrix are presented in the following chapter.

\paragraph{Scope of the first-order approximation.}
For fixed smooth interface deformation functions and
sufficiently small perturbation amplitudes, the first-order
expansion admits an absolute second-order remainder estimate
in the operator norm from the square-integrable primary
current space to the zero-mean scalp observation space.
The constant in this estimate may depend on the reference
model and the prescribed deformation functions.
This estimate does not imply a uniform relative error bound
for individual spectral matrix elements.
A detailed justification is provided in Section 6.10.1.
\section{Analytical Derivation of the First-Order Spectral Mapping}
\label{sec:analytical_derivation}

\subsection{Forward Operator and Null-Space Characterization}
\label{subsec:forward_operator}

\subsubsection{Physical Model and Governing Equation}

Consider a head volume conductor occupying a bounded, connected domain
$\Omega\subset\mathbb R^3$, with a fixed brain source region
$D=B_a\subset\Omega$. The primary current density is denoted by
$\bm J^P\in L^2(D)^3$ and is extended by zero outside $D$.
The electrical conductivity $\sigma(\bm r)$ is assumed to be
piecewise constant, with strictly positive and finite values in
each tissue compartment.

Under the quasistatic approximation, the electric field is given by
\begin{equation}
    \bm E=-\nabla u,
\end{equation}
where $u$ denotes the electric potential. The total current density
consists of the primary current and the volume current:
\begin{equation}
    \bm J^T
    =
    \widetilde{\bm J}^P-\sigma\nabla u,
\end{equation}
where $\widetilde{\bm J}^P$ denotes the zero extension of
$\bm J^P$ from $D$ to $\Omega$.

Charge conservation requires
\begin{equation}
    \nabla\cdot\bm J^T=0.
\end{equation}
Consequently, the governing equation for the EEG forward problem is
\begin{equation}
    \nabla\cdot(\sigma\nabla u)
    =
    \nabla\cdot\widetilde{\bm J}^P
    \quad\text{in }\Omega.
    \label{eq:forward_governing}
\end{equation}

At interfaces between adjacent tissue compartments, the electric
potential and the normal component of the total current are
continuous. Since the primary current vanishes in a neighborhood
of these interfaces, the corresponding interface conditions are
\begin{equation}
    u_i=u_{i+1},
    \qquad
    \sigma_i\partial_n u_i
    =
    \sigma_{i+1}\partial_n u_{i+1}.
    \label{eq:forward_interface}
\end{equation}
Here, both normal derivatives are defined with respect to the same
normal direction.

At the outer boundary $\Gamma=\partial\Omega$, the head is assumed
to be electrically insulated by the surrounding air. Therefore,
the normal component of the total current vanishes:
\begin{equation}
    \bm J^T\cdot\bm n=0
    \quad\text{on }\Gamma.
\end{equation}
Because the primary current is supported entirely within $D$,
this condition reduces to
\begin{equation}
    \partial_n u=0
    \quad\text{on }\Gamma.
    \label{eq:forward_neumann}
\end{equation}

The electric potential is determined only up to an additive
constant. Accordingly, the forward problem is considered in the
quotient space $H^1(\Omega)/\mathbb R$, where potentials differing
by a constant are identified.

\subsubsection{Weak Formulation and Well-Posedness}

Multiplying Eq.~\eqref{eq:forward_governing} by a test function
$\varphi\in H^1(\Omega)$ and integrating over $\Omega$ gives
\begin{equation}
    \int_\Omega
    \sigma\nabla u\cdot\nabla\varphi\,dV
    =
    \int_D
    \bm J^P\cdot\nabla\varphi\,dV.
    \label{eq:forward_weak}
\end{equation}
The outer boundary condition and the interface conditions are
incorporated into this weak formulation.

Assume that the conductivity satisfies
\begin{equation}
    0<\sigma_{\min}
    \leq \sigma(\bm r)
    \leq \sigma_{\max}<\infty
    \quad\text{a.e. in }\Omega.
\end{equation}
Then, by the Poincar\'e inequality and the Lax--Milgram theorem,
Eq.~\eqref{eq:forward_weak} admits a unique weak solution in
$H^1(\Omega)/\mathbb R$.

In particular, uniqueness can be established directly.
Suppose that $u^{(1)}$ and $u^{(2)}$ are two solutions corresponding
to the same primary current. Their difference
$w=u^{(1)}-u^{(2)}$ satisfies
\begin{equation}
    \int_\Omega
    \sigma\nabla w\cdot\nabla\varphi\,dV=0,
    \qquad
    \forall\varphi\in H^1(\Omega).
\end{equation}
Taking $\varphi=w$ yields
\begin{equation}
    \int_\Omega\sigma|\nabla w|^2\,dV=0.
\end{equation}
Since $\sigma$ is strictly positive and $\Omega$ is connected,
$w$ must be a constant. Thus, the electric potential is unique
up to its reference value.

\subsubsection{Definition of the Forward Operator}

The relationship between the primary current density and the
scalp potential can now be formulated as a linear operator.

Let $\Gamma=\partial\Omega$ denote the outer boundary. Define the
forward operator
\begin{equation}
    \mathcal T_{\Omega,\sigma}:
    \mathcal H\longrightarrow H^{1/2}(\Gamma)/\mathbb R,
    \qquad
    \bm J^P\longmapsto [u|_\Gamma],
    \label{eq:forward_operator}
\end{equation}
where
\begin{equation}
    \mathcal H=L^2(D)^3
\end{equation}
is the complete source space, and $[u|_\Gamma]$ denotes the
scalp potential modulo an additive constant.

The linearity of $\mathcal T_{\Omega,\sigma}$ follows directly
from the linearity of the governing equation and its boundary
conditions. Therefore, the scalp potential generated by a linear
combination of primary currents is the corresponding linear
combination of their scalp potentials, up to an additive constant.

This operator provides a mathematical description of the
forward propagation process from the brain source region to the
scalp surface.

\subsubsection{Null Space and Observable Source Space}

A fundamental property of the forward operator is that it is
not injective in general. That is, different primary current
distributions may generate identical scalp observations.

To characterize this non-uniqueness, define the null space of
the forward operator as
\begin{equation}
    \ker\mathcal T_{\Omega,\sigma}
    =
    \left\{
    \bm J^P\in\mathcal H:
    \mathcal T_{\Omega,\sigma}\bm J^P=0
    \right\}.
    \label{eq:forward_nullspace}
\end{equation}

Any source belonging to this null space generates a spatially
constant scalp potential and therefore produces no measurable
scalp potential difference. Such sources are referred to as
silent sources.

The null space also determines which components of a primary
current can be uniquely identified from ideal scalp observations.
In particular, consider two primary currents
$\bm J_1^P$ and $\bm J_2^P$ that produce the same scalp observation:
\begin{equation}
    \mathcal T_{\Omega,\sigma}\bm J_1^P
    =
    \mathcal T_{\Omega,\sigma}\bm J_2^P.
\end{equation}
By linearity, their difference satisfies
\begin{equation}
    \bm J_1^P-\bm J_2^P
    \in\ker\mathcal T_{\Omega,\sigma}.
\end{equation}
Therefore, the scalp observation cannot distinguish between
primary currents that differ only by a silent component.

Since $\mathcal H=L^2(D)^3$ is a Hilbert space and the null space
of a bounded linear operator is closed, the source space admits
the orthogonal decomposition
\begin{equation}
    \mathcal H
    =
    \ker\mathcal T_{\Omega,\sigma}
    \oplus
    \left(\ker\mathcal T_{\Omega,\sigma}\right)^\perp.
    \label{eq:source_orthogonal_decomposition}
\end{equation}

Accordingly, we define the observable source space as
\begin{equation}
    \mathcal H_{\mathrm{obs}}
    =
    \left(\ker\mathcal T_{\Omega,\sigma}\right)^\perp.
    \label{eq:observable_source_space}
\end{equation}

Every primary current can then be uniquely decomposed into
observable and silent components:
\begin{equation}
    \bm J^P
    =
    \bm J_{\mathrm{obs}}^P
    +
    \bm J_{\mathrm{silent}}^P,
\end{equation}
where
\begin{equation}
    \bm J_{\mathrm{obs}}^P\in\mathcal H_{\mathrm{obs}},
    \qquad
    \bm J_{\mathrm{silent}}^P
    \in\ker\mathcal T_{\Omega,\sigma}.
\end{equation}

Consequently, ideal scalp observations uniquely determine the
observable projection of the primary current, whereas its silent
component cannot be identified from these observations.

It is important to distinguish uniqueness from stability.
Although the observable projection is uniquely determined by
exact, noise-free scalp data, its numerical recovery may still
be unstable when the forward operator has small singular values.

The characterization of $\mathcal H_{\mathrm{obs}}$ in terms of
the internal properties of the source region will be established
in the following sections.

\subsection{Null-Space Invariance Under External Geometrical Changes}
\label{subsec:nullspace_invariance}

\subsubsection{Unique Continuation in Source-Free Regions}

We first introduce the unique continuation property of harmonic functions, which provides the mathematical foundation for the null-space invariance result.

Let $U\subset\mathbb R^3$ be a connected open region in which the electric potential satisfies the Laplace equation:
\begin{equation}
    \Delta u=0
    \qquad\text{in }U.
\end{equation}

A fundamental property of harmonic functions is that they are real analytic in the interior of their domain. Consequently, if a harmonic function vanishes on a nonempty open subset of a connected region, it must vanish throughout that region.

We will use a boundary version of this property. Suppose that $u$ is harmonic in a region adjacent to a sufficiently smooth boundary portion $\Gamma_0$, and that it satisfies
\begin{equation}
    u=0,\qquad \partial_nu=0
    \quad\text{on }\Gamma_0.
\end{equation}

Then $u$ must vanish in a neighborhood of $\Gamma_0$ inside the original region.

This result can be understood through a local zero-extension argument. Consider a sufficiently small neighborhood $B$ crossing the boundary portion $\Gamma_0$. Define the extended function
\begin{equation}
    \widetilde u(\mathbf r)=
    \begin{cases}
    u(\mathbf r),&\mathbf r\in B\cap U,\\
    0,&\mathbf r\in B\setminus\overline U.
    \end{cases}
\end{equation}

Since the Dirichlet trace of $u$ vanishes on $\Gamma_0$, the zero extension belongs to $H^1(B)$. Furthermore, for any test function $\varphi\in C_c^\infty(B)$, integration by parts gives
\begin{align}
    \int_B\nabla\widetilde u\cdot\nabla\varphi\,dV
    &=
    \int_{B\cap U}\nabla u\cdot\nabla\varphi\,dV\\
    &=
    -\int_{B\cap U}\Delta u\,\varphi\,dV
    +\int_{\Gamma_0}\partial_nu\,\varphi\,dS\\
    &=0.
\end{align}

Thus, $\widetilde u$ is weakly harmonic in $B$. By interior elliptic regularity, it has a smooth harmonic representative. Since it vanishes in the nonempty open region $B\setminus\overline U$, the interior unique continuation property implies
\begin{equation}
    \widetilde u=0
    \qquad\text{in }B.
\end{equation}

Therefore, the original potential also vanishes inside $U$ near $\Gamma_0$.

If the source-free region is connected, this local result can be extended throughout the entire region:
\begin{equation}
    u=0
    \qquad\text{in }U.
\end{equation}

An important point is that both boundary conditions are required. A zero Dirichlet condition alone is insufficient. For example, the harmonic function $u(x_1,x_2,x_3)=x_3$ vanishes on the plane $x_3=0$, but its normal derivative is nonzero and the function does not vanish in the adjacent region.

This boundary unique continuation property will allow us to propagate the zero potential from the scalp through successive tissue compartments.

\subsubsection{Extension to Multilayer Conductors}

We now consider a multilayer conductor in which the brain source region is surrounded by several source-free tissue compartments.

Let the fixed source region be $D$, and assume that it is entirely contained within the innermost brain compartment. Outside $D$, the conductor consists of nested tissue regions with piecewise constant conductivities
\begin{equation}
    \sigma_1,\sigma_2,\ldots,\sigma_N,
\end{equation}
where
\begin{equation}
    0<\sigma_i<\infty.
\end{equation}

The interfaces are assumed to be sufficiently smooth, and each source-free tissue compartment is connected. The geometry need not be spherical or concentric.

Consider a primary current $\mathbf J^P$ whose scalp potential is spatially constant. By choosing the reference potential appropriately, we can set
\begin{equation}
    u_N=0
    \qquad\text{on }\partial\Omega.
\end{equation}

The insulating boundary condition also gives
\begin{equation}
    \partial_nu_N=0
    \qquad\text{on }\partial\Omega.
\end{equation}

Since the outermost tissue compartment contains no primary current, its potential satisfies
\begin{equation}
    \Delta u_N=0.
\end{equation}

Applying the boundary unique continuation result established in Section 6.2.1, we obtain
\begin{equation}
    u_N=0
    \qquad\text{throughout the outermost compartment}.
\end{equation}

We next consider the interface between the outermost compartment and its adjacent inner compartment. Let their potentials be $u_N$ and $u_{N-1}$, respectively. The physical transmission conditions are
\begin{equation}
    u_{N-1}=u_N,
\end{equation}
and
\begin{equation}
    \sigma_{N-1}\partial_nu_{N-1}
    =
    \sigma_N\partial_nu_N,
\end{equation}
where the same normal direction is used on both sides of the interface.

Since $u_N=0$ throughout the outermost compartment, its potential and normal derivative vanish at the interface. Consequently,
\begin{equation}
    u_{N-1}=0,
\end{equation}
and
\begin{equation}
    \sigma_{N-1}\partial_nu_{N-1}=0.
\end{equation}

Because $\sigma_{N-1}>0$, this gives
\begin{equation}
    \partial_nu_{N-1}=0.
\end{equation}

The inner compartment therefore also satisfies zero Dirichlet and Neumann data on the interface. Since it is source-free and connected, the boundary unique continuation property gives
\begin{equation}
    u_{N-1}=0
    \qquad\text{throughout the compartment}.
\end{equation}

The same argument can be repeated at every internal interface. Eventually, the zero potential propagates into the brain compartment, where it vanishes throughout the region outside the source domain.

The resulting sequence is
\begin{equation}
    \begin{aligned}
    u_N=0
    &\quad\text{in the outermost compartment},\\
    u_{N-1}=0
    &\quad\text{in the adjacent inner compartment},\\
    &\ \vdots\\
    u_1=0
    &\quad\text{in the brain compartment outside }D.
    \end{aligned}
\end{equation}

Thus, for a multilayer conductor, a source that produces no measurable scalp potential must generate an electric potential that vanishes everywhere outside the fixed brain source region.

This result does not require spherical interfaces, identical conductivities, or small geometrical perturbations. It only requires the regularity, connectivity, and positive conductivity assumptions stated above.

\subsubsection{Null-Space Invariance Theorem}

We are now ready to establish the main result of this section.

Consider two head models, denoted by $A$ and $B$, with the following properties:

\begin{enumerate}
    \item Both models contain the same fixed brain source region $D$.
    \item The source space is identical in both models:
    \begin{equation}
        \mathcal H=L^2(D)^3.
    \end{equation}
    \item The conductivity within the source region is the same positive scalar $\sigma_D$.
    \item Outside the source region, each model consists of source-free tissue compartments with positive, finite scalar conductivities.
    \item The outer boundaries and tissue interfaces satisfy the regularity and connectivity conditions required for the unique continuation argument.
    \item Both models satisfy the same insulating outer boundary condition and provide complete continuous scalp potential observations.
\end{enumerate}

The external geometries, tissue thicknesses, number of layers, and conductivities outside $D$ are allowed to differ.

Let the corresponding forward operators be
\begin{equation}
    \mathcal T_A,\qquad \mathcal T_B.
\end{equation}

\paragraph{Theorem 1 (Null-space invariance under external geometrical changes).}

Under the assumptions above, the null spaces of the two forward operators are identical:
\begin{equation}
    \ker\mathcal T_A=\ker\mathcal T_B.
    \label{eq:nullspace_invariance}
\end{equation}

\paragraph{Proof.}

We first establish one direction of the inclusion.

Let
\begin{equation}
    \mathbf J^P\in\ker\mathcal T_A,
\end{equation}
and denote the corresponding electric potential in model $A$ by $u_A$.

By the definition of the null space, the scalp potential is spatially constant. After subtracting this constant, we may choose the reference potential such that
\begin{equation}
    u_A=0
    \qquad\text{on }\partial\Omega_A.
\end{equation}

The insulating boundary condition independently gives
\begin{equation}
    \partial_nu_A=0
    \qquad\text{on }\partial\Omega_A.
\end{equation}

Since there are no primary sources outside $D$, the potential satisfies the homogeneous Laplace equation in every source-free compartment.

By the multilayer unique continuation result established in Section 6.2.2,
\begin{equation}
    u_A=0
    \qquad\text{in }\Omega_A\setminus\overline D.
    \label{eq:zero_outside_source}
\end{equation}

Define the restriction of the potential to the source region as
\begin{equation}
    w=u_A|_D.
\end{equation}

Since $u_A\in H^1(\Omega_A)$ and vanishes outside $D$, its trace on $\partial D$ is zero. Therefore,
\begin{equation}
    w\in H_0^1(D).
\end{equation}

We now use the weak formulation of the forward problem in model $A$:
\begin{equation}
    \int_{\Omega_A}
    \sigma_A\nabla u_A\cdot\nabla\varphi\,dV
    =
    \int_D
    \mathbf J^P\cdot\nabla\varphi\,dV,
    \qquad
    \forall\varphi\in H^1(\Omega_A).
\end{equation}

Because $\nabla u_A=0$ outside $D$, this equation reduces to
\begin{equation}
    \int_D
    \sigma_D\nabla w\cdot\nabla\psi\,dV
    =
    \int_D
    \mathbf J^P\cdot\nabla\psi\,dV,
    \qquad
    \forall\psi\in H^1(D).
    \label{eq:restricted_weak_form}
\end{equation}

To justify that the test function can be arbitrary in $H^1(D)$, we use the Sobolev extension property of the source region. Since $D=B_a$ is a smooth bounded domain, any $\psi\in H^1(D)$ admits an extension to $H^1(\Omega_A)$.

Next, construct a candidate potential in model $B$ by extending $w$ by zero outside the source region:
\begin{equation}
    \widehat u_B(\mathbf r)=
    \begin{cases}
    w(\mathbf r),&\mathbf r\in D,\\
    0,&\mathbf r\in\Omega_B\setminus D.
    \end{cases}
\end{equation}

Since $w\in H_0^1(D)$, its zero extension belongs to $H^1(\Omega_B)$.

For an arbitrary test function $\varphi\in H^1(\Omega_B)$, we have
\begin{align}
    &\int_{\Omega_B}
    \sigma_B\nabla\widehat u_B\cdot\nabla\varphi\,dV\\
    &=
    \int_D
    \sigma_D\nabla w\cdot\nabla\varphi\,dV\\
    &=
    \int_D
    \mathbf J^P\cdot\nabla\varphi\,dV.
\end{align}

The last equality follows from Eq.~\eqref{eq:restricted_weak_form}, since the restriction of $\varphi$ to $D$ belongs to $H^1(D)$.

Therefore, $\widehat u_B$ satisfies the complete weak formulation of the forward problem in model $B$.

By uniqueness of the weak solution up to an additive constant, the actual potential generated by $\mathbf J^P$ in model $B$ differs from $\widehat u_B$ by at most a constant. Since $\widehat u_B$ vanishes on the outer scalp boundary, the corresponding scalp potential is spatially constant.

Consequently,
\begin{equation}
    \mathbf J^P\in\ker\mathcal T_B.
\end{equation}

We have established
\begin{equation}
    \ker\mathcal T_A
    \subseteq
    \ker\mathcal T_B.
\end{equation}

Repeating the same argument with models $A$ and $B$ interchanged gives
\begin{equation}
    \ker\mathcal T_B
    \subseteq
    \ker\mathcal T_A.
\end{equation}

Combining the two inclusions yields
\begin{equation}
    \ker\mathcal T_A=\ker\mathcal T_B.
\end{equation}

This completes the proof. \hfill$\square$

\paragraph{Physical interpretation.}

The theorem establishes that changes in the external head geometry do not alter the complete set of silent brain sources, provided that the source region and its internal conductivity remain fixed.

The underlying reason is that a silent source generates an electric potential that vanishes throughout the source-free region outside $D$. Therefore, the potential associated with such a source is entirely determined by the solution inside the fixed source region. Changing the geometry or conductivity of the external tissues does not affect this potential, because its gradient is already zero throughout those tissues.

It is important to distinguish this result from the invariance of the complete forward operator. Although the null space remains unchanged, the propagation of observable source components can still depend strongly on the external geometry and conductivity distribution.

In particular, the nonzero spectral coefficients and the coupling between different spherical harmonic modes may change when the head geometry is modified. These changes are the subject of the subsequent perturbation analysis.

\subsection{Characterization of the Observable Source Space}
\label{subsec:observable_source_space}

In the previous sections, we defined the complete source space and established that the null space of the EEG forward operator remains unchanged under admissible changes in the external head geometry. We now further investigate the mathematical structure of this null space and derive an explicit characterization of the observable source space.

The key observation is that silent sources are orthogonal to the gradients of all harmonic functions defined within the source region. This property allows us to characterize the observable source space independently of the external head geometry.

\subsubsection{Characterization of Silent Sources}

We first derive a necessary and sufficient condition for a primary current to belong to the null space of the forward operator.

Let $\mathbf J^P\in L^2(D)^3$ be a primary current satisfying
\begin{equation}
    \mathbf J^P\in\ker\mathcal T_{\Omega,\sigma}.
\end{equation}
By the null-space invariance result established in Section~\ref{subsec:nullspace_invariance}, its corresponding electric potential vanishes outside the source region $D$, after an appropriate choice of the potential reference. Therefore, the potential can be represented as
\begin{equation}
    u(\mathbf r)=
    \begin{cases}
        w(\mathbf r),&\mathbf r\in D,\\
        0,&\mathbf r\in\Omega\setminus D,
    \end{cases}
\end{equation}
where
\begin{equation}
    w\in H_0^1(D).
\end{equation}

The weak formulation of the forward problem is
\begin{equation}
    \int_\Omega
    \sigma\nabla u\cdot\nabla\varphi\,dV
    =
    \int_D
    \mathbf J^P\cdot\nabla\varphi\,dV,
    \qquad
    \forall\varphi\in H^1(\Omega).
\end{equation}

Since $\nabla u=0$ outside $D$ and the conductivity within the source region is the constant $\sigma_D$, this equation reduces to
\begin{equation}
    \int_D
    \sigma_D\nabla w\cdot\nabla\psi\,dV
    =
    \int_D
    \mathbf J^P\cdot\nabla\psi\,dV,
    \qquad
    \forall\psi\in H^1(D).
    \label{eq:silent_source_weak}
\end{equation}

Here, arbitrary test functions in $H^1(D)$ can be used because the source region is a smooth bounded domain and admits a Sobolev extension operator.

We now consider a harmonic function $h\in H^1(D)$ satisfying
\begin{equation}
    \Delta h=0
    \qquad\text{in }D,
\end{equation}
where harmonicity is understood in the weak sense:
\begin{equation}
    \int_D\nabla h\cdot\nabla\eta\,dV=0,
    \qquad
    \forall\eta\in H_0^1(D).
\end{equation}

Taking $\psi=h$ in Eq.~\eqref{eq:silent_source_weak} gives
\begin{equation}
    \int_D\mathbf J^P\cdot\nabla h\,dV
    =
    \sigma_D\int_D\nabla w\cdot\nabla h\,dV
    =0,
\end{equation}
where the last equality follows from the weak harmonicity of $h$ and the fact that $w\in H_0^1(D)$.

Consequently, every silent source satisfies
\begin{equation}
    \int_D\mathbf J^P\cdot\nabla h\,dV=0,
    \qquad
    \forall h\in H^1(D),\quad \Delta h=0.
    \label{eq:silent_orthogonality}
\end{equation}

We next prove that this condition is also sufficient.

Suppose that a primary current $\mathbf J^P\in L^2(D)^3$ satisfies Eq.~\eqref{eq:silent_orthogonality}. Consider the following Dirichlet problem: find $w\in H_0^1(D)$ such that
\begin{equation}
    \int_D
    \sigma_D\nabla w\cdot\nabla\eta\,dV
    =
    \int_D
    \mathbf J^P\cdot\nabla\eta\,dV,
    \qquad
    \forall\eta\in H_0^1(D).
    \label{eq:dirichlet_potential}
\end{equation}

Since $\sigma_D>0$, the bilinear form is coercive on $H_0^1(D)$. The Lax--Milgram theorem therefore guarantees the existence and uniqueness of $w$.

For an arbitrary $\varphi\in H^1(D)$, let $h\in H^1(D)$ be the harmonic function having the same boundary trace as $\varphi$. In other words,
\begin{equation}
    \Delta h=0\quad\text{in }D,
    \qquad
    h|_{\partial D}=\varphi|_{\partial D}.
\end{equation}

Such a harmonic extension exists for the bounded smooth domain $D$. Define
\begin{equation}
    \eta=\varphi-h.
\end{equation}
Since $\varphi$ and $h$ have identical boundary traces,
\begin{equation}
    \eta\in H_0^1(D).
\end{equation}

Using Eq.~\eqref{eq:dirichlet_potential}, we obtain
\begin{align}
    \int_D\sigma_D\nabla w\cdot\nabla\varphi\,dV
    &=
    \int_D\sigma_D\nabla w\cdot\nabla\eta\,dV
    +
    \int_D\sigma_D\nabla w\cdot\nabla h\,dV\\
    &=
    \int_D\mathbf J^P\cdot\nabla\eta\,dV.
\end{align}

Here, the second term in the first line vanishes because $w\in H_0^1(D)$ and $h$ is weakly harmonic.

Furthermore, the assumed orthogonality condition gives
\begin{equation}
    \int_D\mathbf J^P\cdot\nabla h\,dV=0.
\end{equation}
Therefore,
\begin{align}
    \int_D\sigma_D\nabla w\cdot\nabla\varphi\,dV
    &=
    \int_D\mathbf J^P\cdot\nabla\eta\,dV\\
    &=
    \int_D\mathbf J^P\cdot\nabla\varphi\,dV.
\end{align}

Thus, Eq.~\eqref{eq:silent_source_weak} holds for every $\varphi\in H^1(D)$.

By extending $w$ by zero outside $D$, we obtain a solution of the complete weak forward problem whose scalp potential is zero. Hence,
\begin{equation}
    \mathbf J^P\in\ker\mathcal T_{\Omega,\sigma}.
\end{equation}

Combining the necessary and sufficient conditions, we obtain the following characterization:
\begin{equation}
    \ker\mathcal T_{\Omega,\sigma}
    =
    \left\{
    \nabla h:
    h\in H^1(D),\ \Delta h=0
    \right\}^{\perp}.
    \label{eq:nullspace_harmonic_gradient}
\end{equation}

The orthogonality in Eq.~\eqref{eq:nullspace_harmonic_gradient} is defined with respect to the standard $L^2(D)^3$ inner product.

This result shows that silent sources are precisely those primary currents that are orthogonal to the gradients of all harmonic functions within the source region.

\subsubsection{Closedness of the Harmonic Gradient Space}

To obtain an exact expression for the observable source space, we must first establish that the space of harmonic gradients is closed in $L^2(D)^3$.

Define
\begin{equation}
    \mathcal V=
    \left\{
    \nabla h:
    h\in H^1(D),\ \Delta h=0
    \right\}
    \subset L^2(D)^3.
    \label{eq:harmonic_gradient_space}
\end{equation}

We now prove that $\mathcal V$ is a closed subspace.

\paragraph{Proposition 1.}
The harmonic gradient space $\mathcal V$ is closed in $L^2(D)^3$.

\paragraph{Proof.}

Consider a sequence
\begin{equation}
    \mathbf v_k=\nabla h_k\in\mathcal V
\end{equation}
that converges in $L^2(D)^3$ to some vector field $\mathbf v$:
\begin{equation}
    \nabla h_k\longrightarrow\mathbf v
    \qquad\text{in }L^2(D)^3.
    \label{eq:gradient_convergence}
\end{equation}

We need to show that there exists a harmonic function $h\in H^1(D)$ such that
\begin{equation}
    \mathbf v=\nabla h.
\end{equation}

First, note that the potential associated with a given gradient is defined only up to an additive constant. We can therefore normalize each $h_k$ by requiring
\begin{equation}
    \int_D h_k\,dV=0.
    \label{eq:zero_mean_harmonic}
\end{equation}

Since $D$ is a bounded, connected Lipschitz domain, the Poincar\'e inequality gives
\begin{equation}
    \|h_k-h_m\|_{L^2(D)}
    \leq
    C_P
    \|\nabla h_k-\nabla h_m\|_{L^2(D)},
\end{equation}
where $C_P$ is the Poincar\'e constant.

Combining this inequality with the definition of the $H^1(D)$ norm yields
\begin{equation}
    \|h_k-h_m\|_{H^1(D)}
    \leq
    C
    \|\nabla h_k-\nabla h_m\|_{L^2(D)^3},
    \label{eq:poincare_gradient}
\end{equation}
for some constant $C>0$.

By Eq.~\eqref{eq:gradient_convergence}, the sequence of gradients is Cauchy in $L^2(D)^3$. Consequently, Eq.~\eqref{eq:poincare_gradient} shows that $\{h_k\}$ is Cauchy in $H^1(D)$.

Since $H^1(D)$ is complete, there exists $h\in H^1(D)$ such that
\begin{equation}
    h_k\longrightarrow h
    \qquad\text{in }H^1(D).
\end{equation}

In particular,
\begin{equation}
    \nabla h_k\longrightarrow\nabla h
    \qquad\text{in }L^2(D)^3.
\end{equation}

Comparing this limit with Eq.~\eqref{eq:gradient_convergence}, we obtain
\begin{equation}
    \mathbf v=\nabla h.
\end{equation}

It remains to show that $h$ is harmonic. Since every $h_k$ is weakly harmonic,
\begin{equation}
    \int_D\nabla h_k\cdot\nabla\eta\,dV=0,
    \qquad
    \forall\eta\in H_0^1(D).
\end{equation}

Taking the limit as $k\to\infty$, using the strong convergence of the gradients, gives
\begin{equation}
    \int_D\nabla h\cdot\nabla\eta\,dV=0,
    \qquad
    \forall\eta\in H_0^1(D).
\end{equation}

Therefore,
\begin{equation}
    \Delta h=0
    \qquad\text{in the weak sense in }D.
\end{equation}

Hence $\nabla h\in\mathcal V$, which proves that $\mathcal V$ is closed in $L^2(D)^3$.

\hfill$\square$

\subsubsection{Observable Source Space Theorem}

We can now combine the null-space characterization and the closedness result to obtain an explicit expression for the complete observable source space.

Recall from Section~\ref{subsec:forward_operator} that
\begin{equation}
    \mathcal H_{\mathrm{obs}}
    =
    \left(\ker\mathcal T_{\Omega,\sigma}\right)^\perp.
\end{equation}

According to Eq.~\eqref{eq:nullspace_harmonic_gradient},
\begin{equation}
    \ker\mathcal T_{\Omega,\sigma}
    =
    \mathcal V^\perp.
\end{equation}

Taking the orthogonal complement of both sides gives
\begin{equation}
    \mathcal H_{\mathrm{obs}}
    =
    \left(\mathcal V^\perp\right)^\perp.
\end{equation}

For a general subspace of a Hilbert space, the double orthogonal complement equals its closure:
\begin{equation}
    \left(\mathcal V^\perp\right)^\perp
    =
    \overline{\mathcal V}.
\end{equation}

However, Proposition 1 establishes that $\mathcal V$ is already closed. Therefore,
\begin{equation}
    \mathcal H_{\mathrm{obs}}
    =
    \mathcal V
    =
    \left\{
    \nabla h:
    h\in H^1(D),\ \Delta h=0
    \right\}.
    \label{eq:observable_harmonic_gradient}
\end{equation}

This gives the complete mathematical characterization of the observable source space.

Furthermore, since $\mathcal H_{\mathrm{obs}}$ and $\ker\mathcal T_{\Omega,\sigma}$ are orthogonal closed subspaces, the complete source space admits the orthogonal decomposition
\begin{equation}
    L^2(D)^3
    =
    \mathcal H_{\mathrm{obs}}
    \oplus
    \ker\mathcal T_{\Omega,\sigma}.
    \label{eq:complete_source_decomposition}
\end{equation}

Consequently, any primary current $\mathbf J^P\in L^2(D)^3$ can be uniquely decomposed as
\begin{equation}
    \mathbf J^P
    =
    \mathbf J_{\mathrm{obs}}^P
    +
    \mathbf J_{\mathrm{silent}}^P,
    \label{eq:source_decomposition}
\end{equation}
where
\begin{equation}
    \mathbf J_{\mathrm{obs}}^P
    \in\mathcal H_{\mathrm{obs}},
    \qquad
    \mathbf J_{\mathrm{silent}}^P
    \in\ker\mathcal T_{\Omega,\sigma}.
\end{equation}

The observable component is the orthogonal projection of the primary current onto the harmonic gradient space. The silent component is its orthogonal residual.

Importantly, Eq.~\eqref{eq:observable_harmonic_gradient} characterizes the complete observable source space without requiring any particular geometry of the external head tissues. The external geometry and conductivity distribution can change the propagation of observable source components, but under the assumptions established in Section~\ref{subsec:nullspace_invariance}, they do not change the underlying observable source space.

This characterization provides the mathematical foundation for constructing an explicit orthonormal basis of observable brain sources in the next section.

\subsection{Construction of an Orthonormal Basis for the Observable Source Space}
\label{subsec:source_basis}

Having established the mathematical structure of the observable source space, we now construct an explicit orthonormal basis for this space. Since the source region is a ball $D=B_a$, the spherical harmonic representation provides a natural way to construct such a basis.

The construction is based on regular solid harmonics, whose gradients form an orthogonal system in $L^2(B_a)^3$. We will show that, after appropriate normalization, these gradients constitute a complete orthonormal basis of the observable source space.

\subsubsection{Regular Solid Harmonics}

Let $Y_{n,j}(\omega)$ denote the real orthonormal spherical harmonics on the unit sphere $\mathbb S^2$, satisfying
\begin{equation}
    \int_{\mathbb S^2}
    Y_{n,j}(\omega)Y_{p,q}(\omega)\,d\omega
    =
    \delta_{np}\delta_{jq},
\end{equation}
and
\begin{equation}
    \Delta_S Y_{n,j}
    =
    -n(n+1)Y_{n,j},
\end{equation}
where $n,p\geq 0$, $1\leq j\leq 2n+1$, and $1\leq q\leq 2p+1$.

In spherical coordinates, the Laplace operator is
\begin{equation}
    \Delta
    =
    \frac{\partial^2}{\partial r^2}
    +
    \frac{2}{r}\frac{\partial}{\partial r}
    +
    \frac{1}{r^2}\Delta_S.
\end{equation}

Consider a separable harmonic function of the form
\begin{equation}
    h(r,\omega)=F(r)Y_{n,j}(\omega).
\end{equation}

Substituting this expression into Laplace's equation, $\Delta h=0$, gives
\begin{equation}
    r^2F''(r)+2rF'(r)-n(n+1)F(r)=0.
\end{equation}

The two independent radial solutions are $r^n$ and $r^{-n-1}$. Since the potential must remain regular at the origin, only the regular solution is admissible inside the source region. Therefore, the regular solid harmonics are defined as
\begin{equation}
    h_{n,j}(\mathbf r)
    =
    r^nY_{n,j}(\omega),
    \qquad n\geq 0.
    \label{eq:solid_harmonics}
\end{equation}

These functions satisfy
\begin{equation}
    \Delta h_{n,j}=0
    \qquad \text{in }B_a.
\end{equation}

Moreover, every harmonic function in $H^1(B_a)$ admits a spherical harmonic expansion in terms of these regular solid harmonics. Consequently, their gradients provide a natural candidate basis for the observable source space characterized in Section~\ref{subsec:observable_source_space}.

Note that the degree-zero solid harmonic is a constant, whose gradient vanishes. It therefore does not contribute to the observable source space.

\subsubsection{Orthonormal Harmonic Gradient Basis}

According to Eq.~\eqref{eq:observable_harmonic_gradient}, the observable source space is
\begin{equation}
    \mathcal H_{\mathrm{obs}}
    =
    \left\{
    \nabla h:
    h\in H^1(B_a),\ \Delta h=0
    \right\}.
\end{equation}

We therefore consider the gradients of the regular solid harmonics:
\begin{equation}
    \nabla h_{n,j}
    =
    \nabla(r^nY_{n,j}).
\end{equation}

To construct an orthonormal basis, we first calculate their inner products.

Since both $h_{n,j}$ and $h_{p,q}$ are harmonic, Green's first identity gives
\begin{equation}
    \begin{aligned}
    &\int_{B_a}
    \nabla h_{n,j}\cdot\nabla h_{p,q}\,dV\\
    &=
    \int_{\partial B_a}
    h_{n,j}\frac{\partial h_{p,q}}{\partial r}\,dS.
    \end{aligned}
\end{equation}

On the spherical boundary $r=a$, we have
\begin{equation}
    h_{n,j}(a,\omega)=a^nY_{n,j}(\omega),
\end{equation}
and
\begin{equation}
    \left.
    \frac{\partial h_{p,q}}{\partial r}
    \right|_{r=a}
    =
    p\,a^{p-1}Y_{p,q}(\omega).
\end{equation}

Using $dS=a^2d\omega$ and the orthonormality of spherical harmonics, we obtain
\begin{equation}
    \int_{B_a}
    \nabla h_{n,j}\cdot\nabla h_{p,q}\,dV
    =
    n a^{2n+1}
    \delta_{np}\delta_{jq}.
    \label{eq:solid_harmonic_gradient_inner_product}
\end{equation}

Therefore, the squared norm of each nonconstant harmonic gradient is
\begin{equation}
    \|\nabla h_{n,j}\|_{L^2(B_a)^3}^2
    =
    n a^{2n+1}.
\end{equation}

We can consequently define the normalized source modes as
\begin{equation}
    \mathbf g_{n,j}(\mathbf r)
    =
    \frac{\nabla(r^nY_{n,j}(\omega))}
    {\sqrt n\,a^{n+1/2}},
    \qquad n\geq1.
    \label{eq:source_basis}
\end{equation}

Substituting Eq.~\eqref{eq:source_basis} into Eq.~\eqref{eq:solid_harmonic_gradient_inner_product}, we obtain
\begin{equation}
    \int_{B_a}
    \mathbf g_{n,j}\cdot\mathbf g_{p,q}\,dV
    =
    \delta_{np}\delta_{jq}.
    \label{eq:source_basis_orthonormality}
\end{equation}

Thus, the normalized harmonic gradients form an orthonormal system in $L^2(B_a)^3$.

\subsubsection{Completeness and Source Decomposition}

We now establish that the constructed orthonormal system spans the entire observable source space.

Recall that every function $h\in H^1(B_a)$ satisfying $\Delta h=0$ admits a spherical harmonic expansion
\begin{equation}
    h(r,\omega)
    =
    \sum_{n=0}^{\infty}
    \sum_{j=1}^{2n+1}
    c_{n,j}r^nY_{n,j}(\omega),
\end{equation}
where the expansion converges in $H^1(B_a)$.

Taking its gradient gives
\begin{equation}
    \nabla h
    =
    \sum_{n=1}^{\infty}
    \sum_{j=1}^{2n+1}
    c_{n,j}\nabla(r^nY_{n,j}).
\end{equation}

Using the normalization in Eq.~\eqref{eq:source_basis}, this becomes
\begin{equation}
    \nabla h
    =
    \sum_{n=1}^{\infty}
    \sum_{j=1}^{2n+1}
    x_{n,j}\mathbf g_{n,j},
\end{equation}
where
\begin{equation}
    x_{n,j}
    =
    c_{n,j}\sqrt n\,a^{n+1/2}.
\end{equation}

Therefore, every element of $\mathcal H_{\mathrm{obs}}$ can be represented as a convergent linear combination of the normalized harmonic gradient modes.

Combining this completeness result with Eq.~\eqref{eq:source_basis_orthonormality}, we conclude that
\begin{equation}
    \mathcal H_{\mathrm{obs}}
    =
    \overline{\operatorname{span}}
    \left\{
    \mathbf g_{n,j}:
    n\geq1,\ 1\leq j\leq2n+1
    \right\}.
    \label{eq:observable_basis_completeness}
\end{equation}

Hence, $\{\mathbf g_{n,j}\}$ constitutes a complete orthonormal basis of the observable source space.

For an arbitrary primary current $\mathbf J^P\in L^2(B_a)^3$, its coefficients with respect to this basis are
\begin{equation}
    x_{n,j}
    =
    \langle\mathbf J^P,\mathbf g_{n,j}\rangle_{L^2(B_a)^3}
    =
    \int_{B_a}
    \mathbf J^P\cdot\mathbf g_{n,j}\,dV.
    \label{eq:source_coefficients}
\end{equation}

By the orthogonal decomposition established in Section~\ref{subsec:observable_source_space}, the primary current can therefore be uniquely decomposed into observable and silent components:
\begin{equation}
    \mathbf J^P
    =
    \sum_{n=1}^{\infty}
    \sum_{j=1}^{2n+1}
    x_{n,j}\mathbf g_{n,j}
    +
    \mathbf J_{\mathrm{silent}}^P.
    \label{eq:source_expansion}
\end{equation}

Here, the observable component is
\begin{equation}
    \mathbf J_{\mathrm{obs}}^P
    =
    \sum_{n=1}^{\infty}
    \sum_{j=1}^{2n+1}
    x_{n,j}\mathbf g_{n,j},
    \label{eq:observable_source_expansion}
\end{equation}
and the residual component satisfies
\begin{equation}
    \mathbf J_{\mathrm{silent}}^P
    \in\ker\mathcal T_{\Omega,\sigma}.
\end{equation}

In particular, the silent component is orthogonal to every observable source mode:
\begin{equation}
    \int_{B_a}
    \mathbf J_{\mathrm{silent}}^P\cdot
    \mathbf g_{n,j}\,dV=0,
    \qquad
    \forall n\geq1,\quad 1\leq j\leq2n+1.
\end{equation}

This result provides a complete representation of the source space in terms of observable harmonic modes and silent residual sources. Importantly, the source basis depends only on the geometry of the fixed source region and its associated inner product. It does not depend on the external head radii, conductivity values, or geometric perturbations.

The source coefficients $x_{n,j}$ will serve as the input coordinates of the spectral mapping matrix derived in the following sections.

\subsection{Exact Spectral Mapping for Concentric Multilayer Spheres}
\label{sec:reference}

Before considering geometric perturbations, we first establish the exact spectral mapping for the reference concentric multilayer spherical model. This reference solution serves as the starting point for the subsequent first-order perturbation analysis.

The key observation is that, owing to the spherical symmetry of the reference geometry and the piecewise constant isotropic conductivities, different spherical harmonic modes are decoupled. Consequently, the original three-dimensional transmission problem can be reduced to a sequence of independent radial problems, one for each spherical harmonic degree.

We first derive the radial solutions and relate their coefficients to the source expansion obtained in Section~\ref{subsec:source_basis}. We then construct interface transfer matrices to propagate the radial coefficients across the different tissue layers. Finally, the outer boundary condition determines the remaining unknown coefficient, leading to an explicit diagonal spectral mapping matrix.

\subsubsection{Radial Solutions and Source Moments}
\label{subsec:radial_solutions}

In the reference concentric multilayer model, the conductivity is constant within each individual region. Outside the source region, the electric potential therefore satisfies Laplace's equation:
\begin{equation}
    \Delta u_{0,i}=0.
\end{equation}

Using the spherical coordinate representation of the Laplace operator,
\begin{equation}
    \Delta
    =
    \frac{\partial^2}{\partial r^2}
    +
    \frac{2}{r}\frac{\partial}{\partial r}
    +
    \frac{1}{r^2}\Delta_S,
\end{equation}
we seek separable solutions of the form
\begin{equation}
    u_{0,i}(r,\omega)=H(r)Y_{n,j}(\omega).
\end{equation}

Substituting this expression into Laplace's equation and using
$\Delta_SY_{n,j}=-n(n+1)Y_{n,j}$ gives the radial equation
\begin{equation}
    r^2H''(r)+2rH'(r)-n(n+1)H(r)=0.
\end{equation}

The two independent solutions are $r^n$ and $r^{-n-1}$. Thus, in each source-free region, the nonconstant part of the electric potential can be expressed as
\begin{equation}
    u_{0,i}(r,\omega)
    =
    \sum_{n=1}^{\infty}
    \sum_{j=1}^{2n+1}
    \left(
    A_{n,j}^{(i)}r^n
    +
    B_{n,j}^{(i)}r^{-n-1}
    \right)Y_{n,j}(\omega).
    \label{eq:radialexp}
\end{equation}

For the innermost region, this expression is valid only in the source-free shell $a<r<R_1$. Inside $B_a$, the potential also contains the particular solution associated with the primary current.

The degree-zero mode is excluded from Eq.~\eqref{eq:radialexp}. Its radial flux vanishes because of the zero net source and the insulating outer boundary. Its remaining constant potential is removed by the reference potential condition.

We next determine the relationship between the source coefficients $x_{n,j}$ and the radial coefficients in the innermost region.

Consider the free-space primary potential generated by the primary current:
\begin{equation}
    u^P(\mathbf r)
    =
    \frac{1}{4\pi\sigma_1}
    \int_{B_a}
    \mathbf J^P(\mathbf s)\cdot
    \nabla_{\mathbf s}
    \frac{1}{|\mathbf r-\mathbf s|}
    \,dV_{\mathbf s}.
    \label{eq:primary_potential}
\end{equation}

For $r>a$, the spherical harmonic addition theorem gives
\begin{equation}
    \frac{1}{4\pi|\mathbf r-\mathbf s|}
    =
    \sum_{n=0}^{\infty}
    \sum_{j=1}^{2n+1}
    \frac{|\mathbf s|^n}{(2n+1)r^{n+1}}
    Y_{n,j}(\widehat{\mathbf s})
    Y_{n,j}(\omega).
\end{equation}

Substituting this expansion into Eq.~\eqref{eq:primary_potential}, and using the definition of the regular solid harmonics
\begin{equation}
    h_{n,j}(\mathbf r)=r^nY_{n,j}(\omega),
\end{equation}
we obtain the exterior expansion
\begin{equation}
    u^P(\mathbf r)
    =
    \sum_{n=1}^{\infty}
    \sum_{j=1}^{2n+1}
    \frac{1}{\sigma_1(2n+1)r^{n+1}}
    \left(
    \int_{B_a}
    \mathbf J^P\cdot\nabla h_{n,j}\,dV
    \right)
    Y_{n,j}(\omega).
\end{equation}

The total potential in the innermost region also contains a harmonic correction that is regular at the origin. Since this correction contains only positive powers of $r$, it cannot change the negative-power coefficients determined by the primary potential.

Therefore, the coefficient of $r^{-n-1}Y_{n,j}$ is
\begin{equation}
    B_{n,j}^{(1)}
    =
    \frac{1}{\sigma_1(2n+1)}
    \int_{B_a}
    \mathbf J^P\cdot\nabla h_{n,j}\,dV.
\end{equation}

Recalling the source basis and its corresponding expansion coefficients from Section~\ref{subsec:source_basis},
\begin{equation}
    \mathbf g_{n,j}
    =
    \frac{\nabla h_{n,j}}{\sqrt n\,a^{n+1/2}},
    \qquad
    x_{n,j}
    =
    \int_{B_a}
    \mathbf J^P\cdot\mathbf g_{n,j}\,dV,
\end{equation}
we obtain
\begin{equation}
    B_{n,j}^{(1)}
    =
    b_nx_{n,j},
    \qquad
    b_n=
    \frac{\sqrt n\,a^{n+1/2}}
    {\sigma_1(2n+1)}.
    \label{eq:bn}
\end{equation}

Equation~\eqref{eq:bn} establishes the connection between the source basis coefficients and the radial solution: each source coefficient $x_{n,j}$ directly determines the negative-power radial coefficient in the innermost source-free region.

This relationship also clarifies the role of the silent source component. If all source moments $x_{n,j}$ vanish, the primary potential vanishes outside $B_a$. Its restriction to $B_a$ has zero trace, and its zero extension satisfies the weak formulation in the admissible perturbed geometries considered here, since the conductivity within $B_a$ remains $\sigma_1$. Uniqueness modulo constants then establishes that the orthogonal residual source produces no external potential.

\subsubsection{Interface Transfer Matrices}
\label{subsec:interface_transfer}

We now derive the relationship between the radial coefficients in adjacent tissue layers.

For a fixed input mode $(n,j)$, define the radial coefficient vector in region $i$ as
\begin{equation}
    \mathbf c_{n,j}^{(i)}
    =
    \begin{pmatrix}
    A_{n,j}^{(i)}\\
    B_{n,j}^{(i)}
    \end{pmatrix}.
\end{equation}

At the interface $r=R_i$, the reference potential satisfies continuity:
\begin{equation}
    u_{0,i}(R_i,\omega)
    =
    u_{0,i+1}(R_i,\omega).
\end{equation}

The conductivity-weighted radial derivative is also continuous:
\begin{equation}
    \sigma_i\partial_ru_{0,i}(R_i,\omega)
    =
    \sigma_{i+1}\partial_ru_{0,i+1}(R_i,\omega).
\end{equation}

Since the spherical harmonic modes are orthogonal, these conditions can be applied independently to each $(n,j)$. Substituting Eq.~\eqref{eq:radialexp} and multiplying the two equations by $R_i^{n+1}$ and $R_i^{n+2}$, respectively, gives
\begin{equation}
    \begin{pmatrix}
    R_i^{2n+1}&1\\
    n\sigma_iR_i^{2n+1}&-(n+1)\sigma_i
    \end{pmatrix}
    \mathbf c_{n,j}^{(i)}
    =
    \begin{pmatrix}
    R_i^{2n+1}&1\\
    n\sigma_{i+1}R_i^{2n+1}&-(n+1)\sigma_{i+1}
    \end{pmatrix}
    \mathbf c_{n,j}^{(i+1)}.
\end{equation}

For convenience, define the interface matrix
\begin{equation}
    \mathbf Q_n(R,\sigma)
    =
    \begin{pmatrix}
    R^{2n+1}&1\\
    n\sigma R^{2n+1}&-(n+1)\sigma
    \end{pmatrix}.
\end{equation}

The interface conditions can then be written compactly as
\begin{equation}
    \mathbf Q_n(R_i,\sigma_i)
    \mathbf c_{n,j}^{(i)}
    =
    \mathbf Q_n(R_i,\sigma_{i+1})
    \mathbf c_{n,j}^{(i+1)}.
\end{equation}

Since
\begin{equation}
    \det\mathbf Q_n(R,\sigma)
    =
    -(2n+1)\sigma R^{2n+1}\neq0,
\end{equation}
the interface matrix is invertible. We can therefore express the radial coefficients in the outer region in terms of those in the inner region:
\begin{equation}
    \mathbf c_{n,j}^{(i+1)}
    =
    \mathbf M_n^{(i)}
    \mathbf c_{n,j}^{(i)},
\end{equation}
where
\begin{equation}
    \mathbf M_n^{(i)}
    =
    \frac{1}{2n+1}
    \begin{pmatrix}
    n+1+n\kappa_i
    &
    (n+1)(1-\kappa_i)R_i^{-2n-1}
    \\
    n(1-\kappa_i)R_i^{2n+1}
    &
    n+(n+1)\kappa_i
    \end{pmatrix},
    \qquad
    \kappa_i=\frac{\sigma_i}{\sigma_{i+1}}.
    \label{eq:transfer}
\end{equation}

The matrix $\mathbf M_n^{(i)}$ describes the relationship between the radial coefficients on the two sides of interface $i$. It depends on the spherical harmonic degree, the interface radius, and the conductivity ratio of the adjacent layers, but is independent of the angular index $j$.

By applying the interface transfer matrices successively, we obtain
\begin{equation}
    \mathbf c_{n,j}^{(i)}
    =
    \mathbf F_n^{(i)}
    \mathbf c_{n,j}^{(1)},
\end{equation}
where the partial transfer matrices are defined as
\begin{equation}
    \mathbf F_n^{(1)}=\mathbf I_2,
    \qquad
    \mathbf F_n^{(i)}
    =
    \mathbf M_n^{(i-1)}
    \cdots
    \mathbf M_n^{(1)}.
\end{equation}

In particular, the total transfer matrix from the innermost region to the outermost region is
\begin{equation}
    \mathbf M_n=\mathbf F_n^{(N)}
    =
    \mathbf M_n^{(N-1)}
    \cdots
    \mathbf M_n^{(1)}.
\end{equation}

The order of matrix multiplication follows the physical ordering of the interfaces and cannot generally be changed.

An additional useful property follows from the determinant of the interface matrix:
\begin{equation}
    \det\mathbf M_n^{(i)}
    =
    \frac{\sigma_i}{\sigma_{i+1}}
    =
    \kappa_i.
\end{equation}

Consequently, the determinant of the total transfer matrix is
\begin{equation}
    \det\mathbf M_n
    =
    \prod_{i=1}^{N-1}\kappa_i
    =
    \frac{\sigma_1}{\sigma_N}.
\end{equation}

Thus, the determinant of the total transfer matrix depends only on the conductivities of the innermost and outermost regions, whereas its individual entries retain information about all intermediate layer radii and conductivities.

\subsubsection{Outer Boundary Condition and Reference Spectrum}
\label{subsec:reference_spectrum}

The transfer matrices establish the relationship between the radial coefficients in different layers. However, the innermost coefficient vector still contains one unknown component because Eq.~\eqref{eq:bn} only determines $B_{n,j}^{(1)}$.

We now use the insulating outer boundary condition to determine this remaining coefficient.

For convenience, introduce the radial row vector
\begin{equation}
    \boldsymbol\rho_n^\top(r)
    =
    \begin{pmatrix}
    r^n&r^{-n-1}
    \end{pmatrix},
\end{equation}
and the boundary row vector
\begin{equation}
    \boldsymbol\ell_n^\top
    =
    \begin{pmatrix}
    n&-(n+1)R_N^{-2n-1}
    \end{pmatrix}.
\end{equation}

Also define the two standard basis vectors
\begin{equation}
    \mathbf e_1=
    \begin{pmatrix}1\\0\end{pmatrix},
    \qquad
    \mathbf e_2=
    \begin{pmatrix}0\\1\end{pmatrix}.
\end{equation}

The outer boundary condition requires zero radial current:
\begin{equation}
    \partial_ru_{0,N}(R_N,\omega)=0.
\end{equation}

For each nonconstant spherical harmonic mode, this condition becomes
\begin{equation}
    nA_{n,j}^{(N)}R_N^{n-1}
    -
    (n+1)B_{n,j}^{(N)}R_N^{-n-2}
    =0.
\end{equation}

Equivalently,
\begin{equation}
    \boldsymbol\ell_n^\top
    \mathbf c_{n,j}^{(N)}
    =0.
\end{equation}

Using the total transfer matrix,
\begin{equation}
    \mathbf c_{n,j}^{(N)}
    =
    \mathbf M_n\mathbf c_{n,j}^{(1)},
\end{equation}
we obtain
\begin{equation}
    \boldsymbol\ell_n^\top
    \mathbf M_n\mathbf c_{n,j}^{(1)}
    =0.
\end{equation}

Define the two scalar coefficients
\begin{equation}
    d_n=
    \boldsymbol\ell_n^\top\mathbf M_n\mathbf e_1,
    \qquad
    e_n=
    \boldsymbol\ell_n^\top\mathbf M_n\mathbf e_2.
\end{equation}

The outer boundary condition can now be expressed as
\begin{equation}
    d_nA_{n,j}^{(1)}
    +
    e_nB_{n,j}^{(1)}
    =0.
\end{equation}

For every $n\geq1$, we have $d_n\neq0$. Otherwise, a nonzero regular homogeneous solution, obtained by setting $B_{n,j}^{(1)}=0$ and $A_{n,j}^{(1)}\neq0$, would satisfy all interface conditions and the insulating outer boundary condition. This contradicts the uniqueness of the homogeneous Neumann problem modulo constants.

In fact, $d_n>0$. To see this, consider the regular radial solution initialized with a positive coefficient of $r^n$. It starts with positive potential and positive radial derivative. Within each layer, its radial equation can be written as
\begin{equation}
    \left(r^2\sigma H'\right)'
    =
    \sigma n(n+1)H.
\end{equation}
As the solution is continued outward, both the potential and radial flux remain positive. The weighted radial flux is continuous across interfaces, so this positivity is preserved throughout the multilayer structure. Evaluating the outer boundary functional therefore gives $d_n>0$.

Combining the outer boundary condition with Eq.~\eqref{eq:bn}, we obtain
\begin{equation}
    A_{n,j}^{(1)}
    =
    -\frac{e_n}{d_n}B_{n,j}^{(1)}
    =
    -\frac{e_n}{d_n}b_nx_{n,j}.
\end{equation}

Consequently, the complete radial coefficient vector in any region can be expressed directly in terms of the source coefficient:
\begin{equation}
    \mathbf c_{n,j}^{(i)}
    =
    b_nx_{n,j}
    \mathbf F_n^{(i)}
    \begin{pmatrix}
    -e_n/d_n\\
    1
    \end{pmatrix}.
\end{equation}

This result allows us to define the reference radial response function:
\begin{equation}
    H_n^{(i)}(r)
    =
    b_n
    \boldsymbol\rho_n^\top(r)
    \mathbf F_n^{(i)}
    \begin{pmatrix}
    -e_n/d_n\\
    1
    \end{pmatrix}.
    \label{eq:H}
\end{equation}

The electric potential in each source-free region is therefore
\begin{equation}
    u_{0,i}(r,\omega)
    =
    \sum_{n=1}^{\infty}
    \sum_{j=1}^{2n+1}
    H_n^{(i)}(r)x_{n,j}Y_{n,j}(\omega).
\end{equation}

The function $H_n^{(i)}(r)$ describes the radial response of the $n$th source mode within region $i$. It incorporates the effects of all tissue interfaces between the source region and the corresponding evaluation point.

We can now evaluate this response at the outer scalp boundary to obtain the spectral mapping coefficient.

Writing the total transfer matrix as
\begin{equation}
    \mathbf M_n=
    \begin{pmatrix}
    m_{11}&m_{12}\\
    m_{21}&m_{22}
    \end{pmatrix},
\end{equation}
the outer negative-power coefficient satisfies
\begin{equation}
    \begin{aligned}
    \frac{B_{n,j}^{(N)}}{b_nx_{n,j}}
    &=
    m_{22}-m_{21}\frac{e_n}{d_n}\\
    &=
    \frac{m_{22}d_n-m_{21}e_n}{d_n}\\
    &=
    \frac{n\det\mathbf M_n}{d_n}.
    \end{aligned}
\end{equation}

The last equality follows directly from the definitions of $d_n$ and $e_n$.

Furthermore, the outer zero-flux condition gives
\begin{equation}
    A_{n,j}^{(N)}
    =
    \frac{n+1}{nR_N^{2n+1}}
    B_{n,j}^{(N)}.
\end{equation}

The scalp potential at $r=R_N$ is therefore
\begin{equation}
    \begin{aligned}
    u_{0,N}(R_N,\omega)
    &=
    \sum_{n,j}
    \left(
    A_{n,j}^{(N)}R_N^n
    +
    B_{n,j}^{(N)}R_N^{-n-1}
    \right)Y_{n,j}(\omega)\\
    &=
    \sum_{n,j}
    \frac{2n+1}{n}
    B_{n,j}^{(N)}R_N^{-n-1}
    Y_{n,j}(\omega).
    \end{aligned}
\end{equation}

Since the scalp observation coefficients are defined by projection onto the orthonormal spherical harmonics,
\begin{equation}
    y_{n,j}
    =
    \int_{\mathbb S^2}
    u_{0,N}(R_N,\omega)Y_{n,j}(\omega)\,d\omega,
\end{equation}
we obtain
\begin{equation}
    y_{n,j}
    =
    \lambda_nx_{n,j},
\end{equation}
where the reference spectral mapping coefficient is
\begin{equation}
    \lambda_n
    =
    H_n^{(N)}(R_N)
    =
    \frac{\sqrt n\,a^{n+1/2}}
    {\sigma_NR_N^{n+1}d_n}.
    \label{eq:lambda}
\end{equation}

Thus, the reference spectral mapping matrix is diagonal:
\begin{equation}
    \mathbf y=\mathbf T_0\mathbf x,
    \qquad
    \mathbf T_0
    =
    \operatorname{diag}_{n\geq1}
    \left(
    \lambda_n\mathbf I_{2n+1}
    \right).
\end{equation}

Equivalently, its individual matrix elements are
\begin{equation}
    [\mathbf T_0]_{(p,q),(n,j)}
    =
    \lambda_n\delta_{pn}\delta_{qj}.
\end{equation}

The diagonal structure follows directly from the rotational symmetry of the reference model: each spherical harmonic source mode produces a scalp potential with the same spherical harmonic degree and angular index. Different modes do not interact.

Importantly, $\lambda_n>0$ for every finite $n\geq1$. Therefore, every basis element of the observable source space has a nonzero scalp response. The silent source component identified in Section~\ref{subsec:source_basis} remains outside the input coordinates $\mathbf x$ and does not contribute to the spectral mapping.

The matrix $\mathbf T_0$ is the exact reference spectral mapping for the concentric multilayer spherical model. In the following sections, we will use this matrix and the corresponding radial response functions $H_n^{(i)}(r)$ to derive the first-order spectral correction caused by independent geometric perturbations of the tissue interfaces.

\subsection{First-Order Perturbation of the Transmission Problem}
\label{subsec:first_order_transmission}

We now introduce independent geometrical perturbations to the tissue interfaces and derive the corresponding first-order correction to the electric potential.

Rather than directly solving the forward problem in the perturbed geometry, we express the perturbed potential as an expansion around the reference solution obtained in Section~\ref{sec:reference}. The first-order correction is then determined by expanding the physical transmission conditions on the moving interfaces.

This approach allows us to transform the geometrically perturbed problem into a set of inhomogeneous transmission conditions defined on the original concentric spherical interfaces.

\subsubsection{Geometrical Perturbation and First-Order Shape Derivative}

Let the $i$th reference interface be a sphere of radius $R_i$. We introduce a small geometrical perturbation through the radial graph
\begin{equation}
    r=R_i+\varepsilon f_i(\omega),
    \label{eq:geometry}
\end{equation}
where $\varepsilon$ is a small perturbation parameter and $f_i(\omega)$ describes the angular distribution of the displacement of the $i$th interface.

The displacement function is expanded in real spherical harmonics:
\begin{equation}
    f_i(\omega)
    =
    \sum_{L=0}^{\infty}
    \sum_{M=1}^{2L+1}
    a_{L,M}^{(i)}Y_{L,M}(\omega).
\end{equation}

Here, $a_{L,M}^{(i)}$ denotes the geometrical perturbation coefficient associated with the spherical harmonic mode $(L,M)$.

We denote the perturbed electric potential in region $i$ by $u_{\varepsilon,i}$. Its first-order expansion at fixed spatial coordinates is
\begin{equation}
    u_{\varepsilon,i}
    =
    u_{0,i}
    +
    \varepsilon u_{1,i}
    +
    o(\varepsilon),
    \label{eq:potential_expansion}
\end{equation}
where $u_{0,i}$ is the reference potential and $u_{1,i}$ is the Eulerian shape derivative.

Since the primary source and the conductivity within each material region are fixed, the first-order correction satisfies
\begin{equation}
    \Delta u_{1,i}=0
    \label{eq:first_order_laplace}
\end{equation}
in the interior of each reference region, including the innermost region in the distributional sense.

It is important to note that $u_{1,i}$ is defined as the derivative at fixed spatial coordinates. Therefore, when expanding the physical boundary conditions on a moving interface, we must account for both the displacement of the evaluation point and the change in the interface normal direction.

The interface expansions below are interpreted through one-sided traces and the moving-boundary chain rule, rather than by assuming smoothness of the potential across a conductivity discontinuity.

\subsubsection{Expansion of the Moving-Interface Boundary Conditions}

We first derive the first-order expansion of the potential and its normal derivative on a moving interface.

For the radial graph in Eq.~\eqref{eq:geometry}, the unit normal oriented toward increasing radius is
\begin{equation}
    \begin{aligned}
    \boldsymbol\nu_{i,\varepsilon}
    &=
    \frac{
    \mathbf e_r
    -
    \varepsilon(R_i+\varepsilon f_i)^{-1}
    \nabla_S f_i
    }{
    \sqrt{
    1+\varepsilon^2(R_i+\varepsilon f_i)^{-2}
    |\nabla_S f_i|^2
    }
    }\\
    &=
    \mathbf e_r
    -
    \frac{\varepsilon}{R_i}\nabla_S f_i
    +
    O(\varepsilon^2).
    \end{aligned}
\end{equation}

Using the radial Taylor expansion and the spherical-coordinate gradient
\begin{equation}
    \nabla u
    =
    \mathbf e_r\partial_ru
    +
    r^{-1}\nabla_Su,
\end{equation}
the potential evaluated on the moving interface, from either side $k$, becomes
\begin{equation}
    u_{\varepsilon,k}|_{\Gamma_{i,\varepsilon}}
    =
    u_{0,k}
    +
    \varepsilon
    \left(
    u_{1,k}
    +
    f_i\partial_ru_{0,k}
    \right)
    +
    o(\varepsilon).
\end{equation}

Similarly, the normal derivative is
\begin{equation}
    \begin{aligned}
    \partial_{\nu_{i,\varepsilon}}
    u_{\varepsilon,k}|_{\Gamma_{i,\varepsilon}}
    &=
    \partial_ru_{0,k}\\
    &\quad+
    \varepsilon
    \left(
    \partial_ru_{1,k}
    +
    f_i\partial_r^2u_{0,k}
    -
    R_i^{-2}
    \nabla_Sf_i\cdot\nabla_Su_{0,k}
    \right)
    +
    o(\varepsilon).
    \end{aligned}
    \label{eq:normalexp}
\end{equation}

All terms on the right-hand side are evaluated at the reference interface $r=R_i$, using the corresponding one-sided traces.

Equation~\eqref{eq:normalexp} contains three first-order contributions: the radial derivative of the shape correction, the displacement of the evaluation point, and the change in the interface normal direction.

We now apply these expansions to the physical transmission conditions.

\paragraph{Potential continuity.}

At the perturbed interface, the physical potential remains continuous:
\begin{equation}
    u_{\varepsilon,i}|_{\Gamma_{i,\varepsilon}}
    =
    u_{\varepsilon,i+1}|_{\Gamma_{i,\varepsilon}}.
\end{equation}

Substituting the first-order expansions gives
\begin{align}
    u_{0,i}
    &=
    u_{0,i+1},\\
    u_{1,i}+f_i\partial_ru_{0,i}
    &=
    u_{1,i+1}+f_i\partial_ru_{0,i+1}.
\end{align}

The first equation is the reference potential continuity condition. The second equation gives the first-order potential jump:
\begin{equation}
    \jump{u_1}_i
    =
    -f_i\jump{\partial_ru_0}_i.
\end{equation}

Here, we define the jump operator as
\begin{equation}
    \jump{w}_i=w_i(R_i)-w_{i+1}(R_i).
\end{equation}

For convenience, introduce the reference interface traces
\begin{align}
    U_i
    &=
    u_{0,i}(R_i)
    =
    u_{0,i+1}(R_i),\\
    Q_i
    &=
    \sigma_i\partial_ru_{0,i}(R_i)
    =
    \sigma_{i+1}\partial_ru_{0,i+1}(R_i).
\end{align}

Here, $Q_i$ denotes the conductivity-weighted radial derivative, rather than the negative of this derivative used for the physical Ohmic current.

Using the continuity of the conductivity-weighted radial derivative, we obtain
\begin{equation}
    \jump{\partial_ru_0}_i
    =
    Q_i
    \left(
    \frac{1}{\sigma_i}
    -
    \frac{1}{\sigma_{i+1}}
    \right).
\end{equation}

Consequently, the first-order potential jump becomes
\begin{equation}
    \jump{u_1}_i
    =
    g_i
    =
    -f_i
    \left(
    \frac{1}{\sigma_i}
    -
    \frac{1}{\sigma_{i+1}}
    \right)Q_i,
    \qquad i<N.
    \label{eq:g}
\end{equation}

This equation shows that the first-order potential jump is determined by the interface displacement, the conductivity contrast, and the reference normal current distribution.

In particular, if the conductivities on both sides of an interface are identical, the first-order potential jump vanishes.

\paragraph{Flux continuity.}

We next consider the continuity of the conductivity-weighted normal derivative:
\begin{equation}
    \sigma_i
    \partial_{\nu_{i,\varepsilon}}u_{\varepsilon,i}
    =
    \sigma_{i+1}
    \partial_{\nu_{i,\varepsilon}}u_{\varepsilon,i+1}.
\end{equation}

Substituting Eq.~\eqref{eq:normalexp} and collecting the first-order terms gives
\begin{equation}
    \jump{\sigma\partial_ru_1}_i
    =
    -f_i\jump{\sigma\partial_r^2u_0}_i
    +
    R_i^{-2}
    \nabla_Sf_i\cdot
    \jump{\sigma\nabla_Su_0}_i.
    \label{eq:flux_jump_intermediate}
\end{equation}

We now simplify the right-hand side using the harmonicity of the reference potential near each interface.

In spherical coordinates, Laplace's equation gives
\begin{equation}
    \partial_r^2u_0
    +
    \frac{2}{r}\partial_ru_0
    +
    \frac{1}{r^2}\Delta_Su_0
    =
    0.
\end{equation}

Multiplying by the conductivity and taking the jump across the interface yields
\begin{equation}
    \jump{\sigma\partial_r^2u_0}_i
    =
    -\frac{2}{R_i}
    \jump{\sigma\partial_ru_0}_i
    -
    \frac{1}{R_i^2}
    \jump{\sigma\Delta_Su_0}_i.
\end{equation}

Since the reference conductivity-weighted radial derivative is continuous,
\begin{equation}
    \jump{\sigma\partial_ru_0}_i=0.
\end{equation}

Furthermore, the reference potential is continuous across the interface, so both sides have the same angular trace $U_i$. Therefore,
\begin{equation}
    \jump{\sigma\partial_r^2u_0}_i
    =
    -\frac{\Delta\sigma_i}{R_i^2}
    \Delta_SU_i,
\end{equation}
where
\begin{equation}
    \Delta\sigma_i=\sigma_i-\sigma_{i+1}.
\end{equation}

Similarly, the continuity of the potential trace implies the continuity of its tangential derivative. Hence,
\begin{equation}
    \jump{\sigma\nabla_Su_0}_i
    =
    \Delta\sigma_i\nabla_SU_i.
\end{equation}

Substituting these identities into Eq.~\eqref{eq:flux_jump_intermediate}, we obtain
\begin{equation}
    \begin{aligned}
    \jump{\sigma\partial_ru_1}_i
    &=
    \frac{\Delta\sigma_i}{R_i^2}
    \left(
    f_i\Delta_SU_i
    +
    \nabla_Sf_i\cdot\nabla_SU_i
    \right).
    \end{aligned}
\end{equation}

Using the surface divergence product rule,
\begin{equation}
    \operatorname{div}_S(f_i\nabla_SU_i)
    =
    f_i\Delta_SU_i
    +
    \nabla_Sf_i\cdot\nabla_SU_i,
\end{equation}
the first-order flux jump can be expressed in the compact form
\begin{equation}
    \jump{\sigma\partial_ru_1}_i
    =
    h_i
    =
    \frac{\Delta\sigma_i}{R_i^2}
    \operatorname{div}_S
    (f_i\nabla_SU_i),
    \qquad i<N.
    \label{eq:h}
\end{equation}

Equations~\eqref{eq:g} and \eqref{eq:h} provide the complete first-order transmission conditions on each internal interface.

\subsubsection{First-Order Outer Boundary Condition}

We now derive the first-order boundary condition at the scalp.

The physical outer boundary is insulating, so the normal derivative of the perturbed potential satisfies
\begin{equation}
    \partial_{\nu_{N,\varepsilon}}
    u_{\varepsilon,N}
    =
    0
    \qquad
    \text{on }\Gamma_{N,\varepsilon}.
\end{equation}

Applying the normal derivative expansion in Eq.~\eqref{eq:normalexp}, we obtain
\begin{equation}
    \partial_ru_{0,N}
    +
    \varepsilon
    \left(
    \partial_ru_{1,N}
    +
    f_N\partial_r^2u_{0,N}
    -
    R_N^{-2}
    \nabla_Sf_N\cdot\nabla_Su_{0,N}
    \right)
    +
    o(\varepsilon)
    =
    0.
\end{equation}

At the reference scalp boundary, the zero-flux condition gives
\begin{equation}
    \partial_ru_{0,N}(R_N,\omega)=0.
\end{equation}

Define the reference scalp potential as
\begin{equation}
    U_N=u_{0,N}(R_N,\omega).
\end{equation}

Using Laplace's equation at the outer boundary,
\begin{equation}
    \partial_r^2u_{0,N}
    =
    -\frac{2}{R_N}\partial_ru_{0,N}
    -
    \frac{1}{R_N^2}\Delta_SU_N,
\end{equation}
and the reference zero-flux condition, we have
\begin{equation}
    \partial_r^2u_{0,N}
    =
    -\frac{1}{R_N^2}\Delta_SU_N.
\end{equation}

Therefore, the first-order outer boundary condition becomes
\begin{equation}
    \partial_ru_{1,N}
    =
    \frac{1}{R_N^2}
    \left(
    f_N\Delta_SU_N
    +
    \nabla_Sf_N\cdot\nabla_SU_N
    \right).
\end{equation}

Multiplying by the outer conductivity gives
\begin{equation}
    \sigma_N\partial_ru_{1,N}(R_N)
    =
    h_N
    =
    \frac{\sigma_N}{R_N^2}
    \operatorname{div}_S
    (f_N\nabla_SU_N).
    \label{eq:hN}
\end{equation}

Thus, the outer geometrical perturbation also generates an inhomogeneous first-order boundary condition, even though the reference outer boundary satisfies zero normal flux.

An important consistency property follows from the surface divergence theorem. Since the spherical surface is closed,
\begin{equation}
    \int_{\mathbb S^2}
    \operatorname{div}_S
    (f_i\nabla_SU_i)\,d\omega
    =
    0.
\end{equation}

Consequently,
\begin{equation}
    \int_{\mathbb S^2}h_i\,d\omega=0,
    \qquad i=1,\ldots,N.
\end{equation}

The first-order flux jumps therefore have zero angular mean, ensuring compatibility with the corresponding Neumann problems.

Note also that the Eulerian shape derivative $u_1$ generally has a potential jump across an internal interface, as shown in Eq.~\eqref{eq:g}. This does not violate the physical continuity of the electric potential, because the actual potential is continuous on the moving interface rather than on the fixed reference interface.

\subsubsection{First-Order Scalp Observation}

Finally, we derive the first-order correction to the scalp observation coefficients.

The perturbed scalp potential is evaluated on the moving outer boundary:
\begin{equation}
    y_{\varepsilon,p,q}
    =
    \int_{\mathbb S^2}
    u_{\varepsilon,N}
    (R_N+\varepsilon f_N,\omega)
    Y_{p,q}(\omega)\,d\omega.
\end{equation}

Using the first-order expansion of the potential on the moving boundary gives
\begin{equation}
    \begin{aligned}
    u_{\varepsilon,N}
    (R_N+\varepsilon f_N,\omega)
    &=
    u_{0,N}(R_N,\omega)\\
    &\quad+
    \varepsilon
    \left(
    u_{1,N}(R_N,\omega)
    +
    f_N\partial_ru_{0,N}(R_N,\omega)
    \right)
    +
    o(\varepsilon).
    \end{aligned}
\end{equation}

However, the reference outer boundary satisfies
\begin{equation}
    \partial_ru_{0,N}(R_N,\omega)=0.
\end{equation}

Therefore, there is no direct first-order radial evaluation contribution from the displacement of the scalp boundary. The first-order scalp observation is determined entirely by $u_{1,N}$:
\begin{equation}
    y_{\varepsilon,p,q}
    =
    \lambda_px_{p,q}
    +
    \varepsilon y_{1,p,q}
    +
    o(\varepsilon),
\end{equation}
where
\begin{equation}
    y_{1,p,q}
    =
    \int_{\mathbb S^2}
    u_{1,N}(R_N,\omega)
    Y_{p,q}(\omega)\,d\omega.
    \label{eq:y1}
\end{equation}

Here, $\lambda_px_{p,q}$ is the reference scalp observation obtained in Section~\ref{subsec:reference_spectrum}, while $y_{1,p,q}$ is the first-order correction caused by the geometrical perturbations of the tissue interfaces.

At this stage, we have transformed the original geometrically perturbed forward problem into a reference-domain problem for the first-order correction $u_1$. Specifically, $u_1$ satisfies Laplace's equation within each reference region, together with the inhomogeneous potential jumps in Eq.~\eqref{eq:g}, the inhomogeneous flux jumps in Eq.~\eqref{eq:h}, and the outer boundary condition in Eq.~\eqref{eq:hN}.

These conditions provide the mathematical starting point for the angular projection and the subsequent construction of the first-order spectral mapping matrix.

\subsection{Angular Projection of the Interface Perturbations}
\label{sec:angular_projection}

In Section~\ref{subsec:first_order_transmission}, we derived the first-order potential and flux jumps on the perturbed interfaces. These quantities are continuous functions on the reference spherical interfaces. To construct the spectral mapping matrix, we now project these interface conditions onto the spherical harmonic basis.

The main objective is to express the projected jumps in terms of the source coefficients $x_{n,j}$ and the geometrical perturbation coefficients $a_{L,M}^{(i)}$. This projection reveals how a geometrical perturbation couples different spherical harmonic modes.

\subsubsection{Reference Interface Responses}

We first introduce two quantities describing the reference electric potential and its conductivity-weighted radial derivative at each interface:
\begin{equation}
    V_n^{(i)}=H_n^{(i)}(R_i),
    \qquad
    W_n^{(i)}
    =
    \sigma_i(H_n^{(i)})'(R_i).
    \label{eq:interface_responses}
\end{equation}

Here, $H_n^{(i)}(r)$ is the reference radial response function derived in Section~\ref{subsec:reference_spectrum}. The quantity $V_n^{(i)}$ describes the potential response of the $n$th source mode at interface $i$, while $W_n^{(i)}$ describes its corresponding radial flux response.

Using the reference spectral expansion, the potential trace and the conductivity-weighted radial derivative at interface $i$ can be expressed as
\begin{equation}
    U_i
    =
    \sum_{n=1}^{\infty}
    \sum_{j=1}^{2n+1}
    V_n^{(i)}x_{n,j}Y_{n,j},
    \label{eq:Ui_expansion}
\end{equation}
and
\begin{equation}
    Q_i
    =
    \sum_{n=1}^{\infty}
    \sum_{j=1}^{2n+1}
    W_n^{(i)}x_{n,j}Y_{n,j}.
    \label{eq:Qi_expansion}
\end{equation}

At the outer scalp boundary, the reference zero-flux condition gives
\begin{equation}
    V_n^{(N)}=\lambda_n,
    \qquad
    W_n^{(N)}=0.
\end{equation}

These interface response coefficients allow us to express the first-order jump conditions entirely in terms of the source expansion coefficients and the reference radial solutions.

\subsubsection{Gaunt Integrals and Angular Gradient Identity}

To perform the angular projection, we introduce the Gaunt integral
\begin{equation}
    G_{pq,LM,nj}
    =
    \int_{\mathbb S^2}
    Y_{p,q}Y_{L,M}Y_{n,j}\,d\omega,
    \label{eq:gaunt}
\end{equation}
which describes the coupling among three spherical harmonic modes.

We also define the angular gradient factor
\begin{equation}
    \chi_{pnL}
    =
    \frac{
    p(p+1)+n(n+1)-L(L+1)
    }{2}.
    \label{eq:chi}
\end{equation}

The role of $\chi_{pnL}$ becomes clear through the following identity.

Recall that the spherical harmonics satisfy
\begin{equation}
    \Delta_SY_{n,j}
    =
    -n(n+1)Y_{n,j}.
\end{equation}

Applying the surface Laplacian product rule to $Y_{p,q}Y_{n,j}$ gives
\begin{equation}
    \begin{aligned}
    \Delta_S(Y_{p,q}Y_{n,j})
    &=
    Y_{p,q}\Delta_SY_{n,j}
    +
    Y_{n,j}\Delta_SY_{p,q}\\
    &\quad+
    2\nabla_SY_{p,q}\cdot\nabla_SY_{n,j}.
    \end{aligned}
\end{equation}

Rearranging this expression, we obtain
\begin{equation}
    \begin{aligned}
    2\nabla_SY_{p,q}\cdot\nabla_SY_{n,j}
    &=
    \Delta_S(Y_{p,q}Y_{n,j})\\
    &\quad+
    [p(p+1)+n(n+1)]
    Y_{p,q}Y_{n,j}.
    \end{aligned}
    \label{eq:gradient_product_identity}
\end{equation}

Multiplying both sides by $Y_{L,M}$ and integrating over the unit sphere, we use the self-adjointness of the surface Laplacian:
\begin{equation}
    \begin{aligned}
    &\int_{\mathbb S^2}
    Y_{L,M}
    \Delta_S(Y_{p,q}Y_{n,j})\,d\omega\\
    &=
    \int_{\mathbb S^2}
    (Y_{p,q}Y_{n,j})
    \Delta_SY_{L,M}\,d\omega\\
    &=
    -L(L+1)G_{pq,LM,nj}.
    \end{aligned}
\end{equation}

Substituting this result into Eq.~\eqref{eq:gradient_product_identity}, we obtain
\begin{equation}
    \int_{\mathbb S^2}
    Y_{L,M}
    \nabla_SY_{p,q}\cdot\nabla_SY_{n,j}
    \,d\omega
    =
    \chi_{pnL}G_{pq,LM,nj}.
    \label{eq:angular_gradient_integral}
\end{equation}

This identity is particularly useful because it converts integrals involving two spherical harmonic gradients and one spherical harmonic into a product of a scalar coefficient and a Gaunt integral.

\subsubsection{Projection of the Potential Jump}

We now project the first-order potential jump derived in Eq.~\eqref{eq:g} onto the spherical harmonic basis.

Recall that
\begin{equation}
    g_i
    =
    -f_i
    \left(
    \frac{1}{\sigma_i}
    -
    \frac{1}{\sigma_{i+1}}
    \right)Q_i.
\end{equation}

The geometrical perturbation function is expanded as
\begin{equation}
    f_i
    =
    \sum_{L=0}^{\infty}
    \sum_{M=1}^{2L+1}
    a_{L,M}^{(i)}Y_{L,M}.
\end{equation}

Substituting this expansion together with Eq.~\eqref{eq:Qi_expansion} gives
\begin{equation}
    \begin{aligned}
    g_i
    &=
    -\left(
    \frac{1}{\sigma_i}
    -
    \frac{1}{\sigma_{i+1}}
    \right)\\
    &\quad\times
    \sum_{L,M,n,j}
    a_{L,M}^{(i)}
    W_n^{(i)}
    x_{n,j}
    Y_{L,M}Y_{n,j}.
    \end{aligned}
\end{equation}

The spherical harmonic coefficient of the potential jump is defined as
\begin{equation}
    g_{p,q}^{(i)}
    =
    \int_{\mathbb S^2}
    g_iY_{p,q}\,d\omega.
\end{equation}

Using the definition of the Gaunt integral, we obtain
\begin{equation}
    \begin{aligned}
    g_{p,q}^{(i)}
    &=
    -\left(
    \frac{1}{\sigma_i}
    -
    \frac{1}{\sigma_{i+1}}
    \right)\\
    &\quad\times
    \sum_{L,M,n,j}
    a_{L,M}^{(i)}
    W_n^{(i)}
    G_{pq,LM,nj}
    x_{n,j},
    \qquad i<N.
    \end{aligned}
    \label{eq:gproj}
\end{equation}

Thus, the projected potential jump is expressed directly as a linear combination of the source coefficients, with the coupling determined by the geometrical perturbation coefficients and the Gaunt integrals.

\subsubsection{Projection of the Flux Jump}

We next project the first-order flux jump onto the spherical harmonic basis.

For an internal interface, Eq.~\eqref{eq:h} gives
\begin{equation}
    h_i
    =
    \frac{\Delta\sigma_i}{R_i^2}
    \operatorname{div}_S(f_i\nabla_SU_i).
\end{equation}

Its spherical harmonic coefficient is
\begin{equation}
    h_{p,q}^{(i)}
    =
    \frac{\Delta\sigma_i}{R_i^2}
    \int_{\mathbb S^2}
    Y_{p,q}
    \operatorname{div}_S(f_i\nabla_SU_i)
    \,d\omega.
\end{equation}

Using integration by parts on the closed unit sphere, we obtain
\begin{equation}
    \begin{aligned}
    &\int_{\mathbb S^2}
    Y_{p,q}
    \operatorname{div}_S(f_i\nabla_SU_i)\,d\omega\\
    &=
    -\int_{\mathbb S^2}
    f_i\nabla_SY_{p,q}\cdot\nabla_SU_i\,d\omega.
    \end{aligned}
    \label{eq:surface_integration_by_parts}
\end{equation}

Substituting the expansions of $f_i$ and $U_i$ gives
\begin{equation}
    \begin{aligned}
    h_{p,q}^{(i)}
    &=
    -\frac{\Delta\sigma_i}{R_i^2}
    \sum_{L,M,n,j}
    a_{L,M}^{(i)}
    V_n^{(i)}x_{n,j}\\
    &\quad\times
    \int_{\mathbb S^2}
    Y_{L,M}
    \nabla_SY_{p,q}\cdot\nabla_SY_{n,j}
    \,d\omega.
    \end{aligned}
\end{equation}

Applying the angular gradient identity in Eq.~\eqref{eq:angular_gradient_integral}, we arrive at
\begin{equation}
    \begin{aligned}
    h_{p,q}^{(i)}
    &=
    -\frac{\Delta\sigma_i}{R_i^2}
    \sum_{L,M,n,j}
    a_{L,M}^{(i)}
    V_n^{(i)}
    \chi_{pnL}\\
    &\quad\times
    G_{pq,LM,nj}
    x_{n,j},
    \qquad i<N.
    \end{aligned}
    \label{eq:hproj}
\end{equation}

For the outer scalp boundary, the first-order flux condition is given by Eq.~\eqref{eq:hN}:
\begin{equation}
    h_N
    =
    \frac{\sigma_N}{R_N^2}
    \operatorname{div}_S(f_N\nabla_SU_N).
\end{equation}

Since the reference scalp potential has the expansion
\begin{equation}
    U_N
    =
    \sum_{n,j}\lambda_nx_{n,j}Y_{n,j},
\end{equation}
the same projection procedure gives
\begin{equation}
    \begin{aligned}
    h_{p,q}^{(N)}
    &=
    -\frac{\sigma_N}{R_N^2}
    \sum_{L,M,n,j}
    a_{L,M}^{(N)}
    \lambda_n
    \chi_{pnL}\\
    &\quad\times
    G_{pq,LM,nj}
    x_{n,j}.
    \end{aligned}
    \label{eq:hnproj}
\end{equation}

The outer boundary expression differs from the internal-interface expression in two respects. First, its conductivity factor is $\sigma_N$ rather than the conductivity contrast $\Delta\sigma_i$. Second, its reference potential response is the scalp coefficient $\lambda_n$.

This distinction follows directly from the different physical boundary conditions at internal interfaces and at the insulating scalp boundary.

\subsubsection{Summary of the Projected Interface Conditions}

The results of this section can be summarized as follows.

For each internal interface $i<N$, the projected potential jump is
\begin{equation}
    g_{p,q}^{(i)}
    =
    -\left(
    \frac{1}{\sigma_i}
    -
    \frac{1}{\sigma_{i+1}}
    \right)
    \sum_{L,M,n,j}
    a_{L,M}^{(i)}
    W_n^{(i)}
    G_{pq,LM,nj}
    x_{n,j},
\end{equation}
and the projected flux jump is
\begin{equation}
    \begin{aligned}
    h_{p,q}^{(i)}
    &=
    -\frac{\Delta\sigma_i}{R_i^2}
    \sum_{L,M,n,j}
    a_{L,M}^{(i)}
    V_n^{(i)}
    \chi_{pnL}\\
    &\quad\times
    G_{pq,LM,nj}
    x_{n,j}.
    \end{aligned}
\end{equation}

At the outer scalp boundary, the projected flux condition is
\begin{equation}
    \begin{aligned}
    h_{p,q}^{(N)}
    &=
    -\frac{\sigma_N}{R_N^2}
    \sum_{L,M,n,j}
    a_{L,M}^{(N)}
    \lambda_n
    \chi_{pnL}\\
    &\quad\times
    G_{pq,LM,nj}
    x_{n,j}.
    \end{aligned}
\end{equation}

These expressions establish the explicit angular coupling between the geometrical perturbations and the source modes.

In particular, the output mode $(p,q)$ depends on the source mode $(n,j)$ through the perturbation mode $(L,M)$, with the coupling strength determined by the Gaunt integral and the angular gradient factor.

The projected interface conditions provide the inhomogeneous data required to solve the first-order radial problems in the next section.

\subsection{Solution of the First-Order Radial Problems}
\label{subsec:first_order_radial}

We now solve the first-order transmission problem using the projected interface conditions derived in Section~\ref{sec:angular_projection}.

For each output mode $(p,q)$, the first-order potential is harmonic within every reference region. Therefore, its radial dependence can be expressed as
\begin{equation}
    u_{1,i}(r,\omega)
    =
    \sum_{p=1}^{\infty}
    \sum_{q=1}^{2p+1}
    \left(
    C_{p,q}^{(i)}r^p
    +
    D_{p,q}^{(i)}r^{-p-1}
    \right)Y_{p,q}(\omega).
\end{equation}

For convenience, define the radial coefficient vector
\begin{equation}
    \mathbf w_{p,q}^{(i)}
    =
    \begin{pmatrix}
    C_{p,q}^{(i)}\\
    D_{p,q}^{(i)}
    \end{pmatrix}.
\end{equation}

Since the source region remains fixed and the first-order correction is harmonic, regularity at the origin requires
\begin{equation}
    D_{p,q}^{(1)}=0.
\end{equation}

Thus, the initial coefficient vector has the form
\begin{equation}
    \mathbf w_{p,q}^{(1)}
    =
    \mathbf e_1 C_{p,q}^{(1)},
    \qquad
    \mathbf e_1=
    \begin{pmatrix}
    1\\0
    \end{pmatrix}.
\end{equation}

\subsubsection{Inhomogeneous Interface Transfer}

We first derive the relationship between the radial coefficient vectors in adjacent regions.

From the projected potential jump and flux jump, we have
\begin{equation}
    \begin{aligned}
    &R_i^{2p+1}
    \left(C_{p,q}^{(i)}-C_{p,q}^{(i+1)}\right)
    +
    D_{p,q}^{(i)}-D_{p,q}^{(i+1)}
    =
    R_i^{p+1}g_{p,q}^{(i)},\\
    &\sigma_i
    \left[
    pR_i^{2p+1}C_{p,q}^{(i)}
    -(p+1)D_{p,q}^{(i)}
    \right]\\
    &\quad-
    \sigma_{i+1}
    \left[
    pR_i^{2p+1}C_{p,q}^{(i+1)}
    -(p+1)D_{p,q}^{(i+1)}
    \right]
    =
    R_i^{p+2}h_{p,q}^{(i)}.
    \end{aligned}
\end{equation}

Using the interface matrix defined in Section~\ref{subsec:interface_transfer}, these equations can be written compactly as
\begin{equation}
    \begin{aligned}
    &\mathbf Q_p(R_i,\sigma_i)
    \mathbf w_{p,q}^{(i)}
    -
    \mathbf Q_p(R_i,\sigma_{i+1})
    \mathbf w_{p,q}^{(i+1)}\\
    &=
    \begin{pmatrix}
    R_i^{p+1}g_{p,q}^{(i)}\\
    R_i^{p+2}h_{p,q}^{(i)}
    \end{pmatrix}.
    \end{aligned}
\end{equation}

Since $\mathbf Q_p(R_i,\sigma_{i+1})$ is invertible, we obtain
\begin{equation}
    \mathbf w_{p,q}^{(i+1)}
    =
    \mathbf M_p^{(i)}
    \mathbf w_{p,q}^{(i)}
    +
    \mathbf s_{p,q}^{(i)},
    \label{eq:first_order_transfer}
\end{equation}
where $\mathbf M_p^{(i)}$ is the same reference transfer matrix derived in Section~\ref{subsec:interface_transfer}, and
\begin{equation}
    \mathbf s_{p,q}^{(i)}
    =
    -\mathbf Q_p(R_i,\sigma_{i+1})^{-1}
    \begin{pmatrix}
    R_i^{p+1}g_{p,q}^{(i)}\\
    R_i^{p+2}h_{p,q}^{(i)}
    \end{pmatrix}.
    \label{eq:inhomogeneous_source}
\end{equation}

The vector $\mathbf s_{p,q}^{(i)}$ represents the inhomogeneous contribution generated by the first-order potential and flux jumps at interface $i$.

Using the explicit inverse of the interface matrix,
\begin{equation}
    \mathbf Q_p(R,\sigma)^{-1}
    =
    \frac{1}{2p+1}
    \begin{pmatrix}
    (p+1)R^{-2p-1}&R^{-2p-1}/\sigma\\
    p&-1/\sigma
    \end{pmatrix},
\end{equation}
we can express the inhomogeneous vector explicitly as
\begin{equation}
    \mathbf s_{p,q}^{(i)}
    =
    -\frac{1}{2p+1}
    \begin{pmatrix}
    R_i^{-p}
    \left[
    (p+1)g_{p,q}^{(i)}
    +
    R_i h_{p,q}^{(i)}/\sigma_{i+1}
    \right]\\
    R_i^{p+1}
    \left[
    pg_{p,q}^{(i)}
    -
    R_i h_{p,q}^{(i)}/\sigma_{i+1}
    \right]
    \end{pmatrix}.
    \label{eq:explicit_inhomogeneous_vector}
\end{equation}

Alternatively, this expression can be separated into contributions from the potential jump and the flux jump:
\begin{equation}
    \mathbf s_{p,q}^{(i)}
    =
    \mathbf k_{p,g}^{(i)}g_{p,q}^{(i)}
    +
    \mathbf k_{p,h}^{(i)}h_{p,q}^{(i)},
\end{equation}
where
\begin{equation}
    \mathbf k_{p,g}^{(i)}
    =
    -\frac{1}{2p+1}
    \begin{pmatrix}
    (p+1)R_i^{-p}\\
    pR_i^{p+1}
    \end{pmatrix},
\end{equation}
and
\begin{equation}
    \mathbf k_{p,h}^{(i)}
    =
    \frac{1}{(2p+1)\sigma_{i+1}}
    \begin{pmatrix}
    -R_i^{1-p}\\
    R_i^{p+2}
    \end{pmatrix}.
\end{equation}

These inhomogeneous vectors are mathematical representations of the effects of the moving interfaces. They do not represent additional physical primary currents.

\subsubsection{Accumulation of Contributions Across Multiple Interfaces}

We next combine the contributions from all internal interfaces.

Recall the partial transfer matrices
\begin{equation}
    \mathbf F_p^{(k)}
    =
    \mathbf M_p^{(k-1)}
    \cdots
    \mathbf M_p^{(1)},
\end{equation}
and define
\begin{equation}
    \mathbf P_p^{(k\leftarrow i)}
    =
    \mathbf M_p^{(k-1)}
    \cdots
    \mathbf M_p^{(i)},
\end{equation}
where the empty product is the identity matrix.

Applying Eq.~\eqref{eq:first_order_transfer} successively, the radial coefficient vector in region $k$ can be expressed as
\begin{equation}
    \mathbf w_{p,q}^{(k)}
    =
    \mathbf F_p^{(k)}
    \mathbf w_{p,q}^{(1)}
    +
    \sum_{i=1}^{k-1}
    \mathbf P_p^{(k\leftarrow i+1)}
    \mathbf s_{p,q}^{(i)}.
    \label{eq:first_order_multilayer_solution}
\end{equation}

In particular, for the outermost region,
\begin{equation}
    \mathbf w_{p,q}^{(N)}
    =
    \mathbf M_p
    \mathbf e_1 C_{p,q}^{(1)}
    +
    \mathbf S_{p,q},
\end{equation}
where the accumulated inhomogeneous contribution is defined as
\begin{equation}
    \mathbf S_{p,q}
    =
    \sum_{i<N}
    \mathbf P_p^{(N\leftarrow i+1)}
    \mathbf s_{p,q}^{(i)}.
    \label{eq:accumulated_source}
\end{equation}

This expression separates the first-order radial solution into two parts: the homogeneous propagation of the unknown innermost coefficient and the accumulated contributions generated by all internal interfaces.

\subsubsection{Determination of the Innermost Coefficient}

The remaining unknown coefficient $C_{p,q}^{(1)}$ is determined by the first-order outer boundary condition.

Recall that
\begin{equation}
    \sigma_N\partial_ru_{1,N}(R_N,\omega)
    =
    h_N(\omega).
\end{equation}

Projecting this condition onto the spherical harmonic mode $(p,q)$ gives
\begin{equation}
    \sigma_N
    \left[
    pC_{p,q}^{(N)}R_N^{p-1}
    -(p+1)D_{p,q}^{(N)}R_N^{-p-2}
    \right]
    =
    h_{p,q}^{(N)}.
\end{equation}

Using the outer boundary row vector
\begin{equation}
    \boldsymbol\ell_p^\top
    =
    \begin{pmatrix}
    p&-(p+1)R_N^{-2p-1}
    \end{pmatrix},
\end{equation}
the boundary condition can be written as
\begin{equation}
    \boldsymbol\ell_p^\top
    \mathbf w_{p,q}^{(N)}
    =
    t_{p,q},
    \qquad
    t_{p,q}
    =
    \frac{R_N^{1-p}}{\sigma_N}h_{p,q}^{(N)}.
    \label{eq:first_order_outer_condition}
\end{equation}

Substituting the expression for $\mathbf w_{p,q}^{(N)}$ gives
\begin{equation}
    \boldsymbol\ell_p^\top
    \left(
    \mathbf M_p\mathbf e_1C_{p,q}^{(1)}
    +
    \mathbf S_{p,q}
    \right)
    =
    t_{p,q}.
\end{equation}

Recalling the definition
\begin{equation}
    d_p
    =
    \boldsymbol\ell_p^\top
    \mathbf M_p\mathbf e_1,
\end{equation}
we obtain
\begin{equation}
    C_{p,q}^{(1)}
    =
    \frac{
    t_{p,q}
    -
    \boldsymbol\ell_p^\top\mathbf S_{p,q}
    }{d_p}.
    \label{eq:first_order_initial_coefficient}
\end{equation}

Substituting this expression into Eq.~\eqref{eq:first_order_multilayer_solution}, we obtain the complete first-order radial solution:
\begin{equation}
    \begin{aligned}
    \mathbf w_{p,q}^{(k)}
    &=
    \frac{\mathbf F_p^{(k)}\mathbf e_1}{d_p}
    \left(
    t_{p,q}
    -
    \boldsymbol\ell_p^\top\mathbf S_{p,q}
    \right)\\
    &\quad+
    \sum_{i<k}
    \mathbf P_p^{(k\leftarrow i+1)}
    \mathbf s_{p,q}^{(i)}.
    \end{aligned}
    \label{eq:inhomogeneous}
\end{equation}

Equation~\eqref{eq:inhomogeneous} provides the first-order radial coefficients in every tissue region. All quantities on its right-hand side are determined by the reference transfer matrices and the projected interface data derived in Section~\ref{sec:angular_projection}.

\subsubsection{First-Order Scalp Observation}

The first-order scalp observation coefficient is obtained by evaluating the first-order potential at the reference outer radius and projecting it onto the corresponding spherical harmonic:
\begin{equation}
    y_{1,p,q}
    =
    \int_{\mathbb S^2}
    u_{1,N}(R_N,\omega)
    Y_{p,q}(\omega)\,d\omega.
\end{equation}

Since
\begin{equation}
    u_{1,N}(R_N,\omega)
    =
    \sum_{p,q}
    \left(
    C_{p,q}^{(N)}R_N^p
    +
    D_{p,q}^{(N)}R_N^{-p-1}
    \right)Y_{p,q}(\omega),
\end{equation}
we obtain
\begin{equation}
    y_{1,p,q}
    =
    \boldsymbol\rho_p^\top(R_N)
    \mathbf w_{p,q}^{(N)},
    \label{eq:first_order_scalp}
\end{equation}
where
\begin{equation}
    \boldsymbol\rho_p^\top(R_N)
    =
    \begin{pmatrix}
    R_N^p&R_N^{-p-1}
    \end{pmatrix}.
\end{equation}

Substituting Eq.~\eqref{eq:inhomogeneous} into Eq.~\eqref{eq:first_order_scalp} gives an explicit expression for the first-order scalp observation in terms of all projected interface contributions.

\subsubsection{The Degree-Zero Mode}

The preceding derivation assumes $p\geq1$. The degree-zero mode requires separate treatment because its radial flux is identically zero in every source-free region.

Since the projected first-order flux jumps satisfy
\begin{equation}
    h_{0,1}^{(i)}=0,
    \qquad i=1,\ldots,N,
\end{equation}
the degree-zero first-order potential is constant within each region:
\begin{equation}
    u_{1,i}^{(0)}=c_iY_{0,1}.
\end{equation}

The potential jump condition gives
\begin{equation}
    c_i-c_{i+1}=g_{0,1}^{(i)}.
\end{equation}

The scalp reference condition fixes the outermost constant:
\begin{equation}
    c_N=0.
\end{equation}

Consequently,
\begin{equation}
    c_i
    =
    \sum_{k=i}^{N-1}g_{0,1}^{(k)}.
\end{equation}

These piecewise constant contributions are required to describe the complete first-order potential within the different regions. However, the scalp constant is removed by the reference potential condition, and the degree-zero mode does not enter the nonconstant scalp spectral mapping.

Therefore, the spectral mapping derived in the following sections is restricted to $p\geq1$.

\subsection{Auxiliary Field and Explicit Spectral Matrix}
\label{sec:matrix}

Although Eq.~\eqref{eq:inhomogeneous} provides the complete first-order potential in every tissue region, directly computing all radial coefficients is not necessary when our primary interest is the scalp observation. A more direct expression can be obtained by introducing an auxiliary harmonic field and applying Green's second identity.

For each output mode $(p,q)$ with $p\geq1$, we introduce an auxiliary field
\begin{equation}
    z_{p,q}^{(i)}(r,\omega)
    =
    Z_p^{(i)}(r)Y_{p,q}(\omega),
\end{equation}
which satisfies the homogeneous transmission problem in the reference multilayer model. Specifically, the auxiliary field satisfies
\begin{equation}
    \begin{cases}
    \nabla^2 z_{p,q}^{(i)}=0,
    &\text{in each region},\\
    [z_{p,q}]_i=0,
    &i<N,\\
    [\sigma\partial_r z_{p,q}]_i=0,
    &i<N,\\
    \sigma_N\partial_r z_{p,q}^{(N)}
    =Y_{p,q}(\omega),
    &r=R_N,
    \end{cases}
\end{equation}
together with regularity at the origin.

The prescribed outer boundary datum has zero spherical mean because $p\geq1$, ensuring compatibility with the Neumann problem.

Since the auxiliary field satisfies homogeneous internal transmission conditions, its radial coefficients can be propagated using the same reference transfer matrices introduced previously. In the innermost region, regularity requires
\begin{equation}
    Z_p^{(1)}(r)=\alpha_p r^p.
\end{equation}

Using the outer boundary condition and the definition of $d_p$, we obtain
\begin{equation}
    Z_p^{(i)}(r)
    =
    \frac{R_N^{1-p}}{\sigma_N d_p}
    \boldsymbol\rho_p^\top(r)
    \mathbf F_p^{(i)}
    \mathbf e_1.
    \label{eq:Z}
\end{equation}

For subsequent calculations, define the auxiliary interface responses
\begin{equation}
    \widehat V_p^{(i)}
    =
    Z_p^{(i)}(R_i),
    \qquad
    \widehat W_p^{(i)}
    =
    \sigma_i(Z_p^{(i)})'(R_i).
\end{equation}

\subsubsection{Application of Green's Second Identity}

We now establish a direct relationship between the first-order scalp observation and the inhomogeneous interface data.

Both the first-order potential $u_{1,i}$ and the auxiliary field $z_{p,q}^{(i)}$ are harmonic within each reference region. Applying Green's second identity gives
\begin{equation}
    \int_{\partial\Omega_i}
    \sigma_i
    \left(
    z_{p,q}\partial_\nu u_{1,i}
    -
    u_{1,i}\partial_\nu z_{p,q}
    \right)
    \,\mathrm dS
    =0,
\end{equation}
where $\nu$ denotes the outward unit normal of region $\Omega_i$.

Summing over all regions yields
\begin{equation}
    0=
    \sum_i
    \int_{\partial\Omega_i}
    \sigma_i
    \left(
    z_{p,q}\partial_\nu u_{1,i}
    -
    u_{1,i}\partial_\nu z_{p,q}
    \right)
    \,\mathrm dS.
\end{equation}

We next evaluate the contributions from the internal interfaces and the outer scalp boundary separately.

At an internal interface $\Gamma_i$, the outward normals of the two adjacent regions point in opposite directions. Using the first-order interface conditions
\begin{equation}
    [u_1]_i=g_i,
    \qquad
    [\sigma\partial_r u_1]_i=h_i,
\end{equation}
together with the homogeneous transmission conditions of the auxiliary field, the combined contribution from the two adjacent regions becomes
\begin{equation}
    \int_{\Gamma_i}
    \left(
    z_{p,q}h_i
    -
    \sigma_i\partial_r z_{p,q}g_i
    \right)
    \,\mathrm dS.
\end{equation}

At the outer boundary $\Gamma_N$, the first-order flux condition is
\begin{equation}
    \sigma_N\partial_r u_{1,N}=h_N,
\end{equation}
while the auxiliary field satisfies
\begin{equation}
    \sigma_N\partial_r z_{p,q}^{(N)}
    =
    Y_{p,q}(\omega).
\end{equation}

Therefore, the outer boundary contribution is
\begin{equation}
    \int_{\Gamma_N}
    \left(
    z_{p,q}h_N
    -
    u_{1,N}Y_{p,q}
    \right)
    \,\mathrm dS.
\end{equation}

Combining all interface and outer boundary contributions, we obtain
\begin{equation}
    \begin{aligned}
    \int_{\Gamma_N}u_{1,N}Y_{p,q}\,\mathrm dS
    &=
    \sum_{i<N}
    \int_{\Gamma_i}
    \left(
    z_{p,q}h_i
    -
    \sigma_i\partial_r z_{p,q}g_i
    \right)\mathrm dS\\
    &\quad+
    \int_{\Gamma_N}z_{p,q}h_N\,\mathrm dS.
    \end{aligned}
\end{equation}

On the reference spherical interfaces, the surface element is
\begin{equation}
    \mathrm dS=R_i^2\mathrm d\omega.
\end{equation}

Recalling the definition of the scalp spectral coefficient,
\begin{equation}
    y_{1,p,q}
    =
    \int_{\mathbb S^2}
    u_{1,N}(R_N,\omega)
    Y_{p,q}(\omega)\,\mathrm d\omega,
\end{equation}
and substituting the auxiliary interface responses, we arrive at
\begin{equation}
    \begin{aligned}
    y_{1,p,q}
    &=
    \sum_{i<N}
    \frac{R_i^2}{R_N^2}
    \left(
    \widehat V_p^{(i)}h_{p,q}^{(i)}
    -
    \widehat W_p^{(i)}g_{p,q}^{(i)}
    \right)\\
    &\quad+
    \widehat V_p^{(N)}h_{p,q}^{(N)}.
    \end{aligned}
    \label{eq:greenresult}
\end{equation}

Equation~\eqref{eq:greenresult} is a key intermediate result. It expresses the first-order scalp observation directly in terms of the projected potential and flux jumps at all interfaces, without explicitly solving for the first-order radial coefficients in every region.

\subsubsection{Derivation of the Internal Interface Spectral Matrix}

We now substitute the projected interface conditions derived in Section~\ref{sec:angular_projection} into Eq.~\eqref{eq:greenresult}.

Consider a single input source mode $x_{n,j}$ and a single geometric perturbation mode $a_{L,M}^{(i)}Y_{L,M}$ at an internal interface $i<N$. For convenience, write
\begin{equation}
    G=G_{pq,LM,nj}.
\end{equation}

The corresponding potential jump is
\begin{equation}
    g_{p,q}^{(i)}
    =
    -\left(
    \frac{1}{\sigma_i}
    -
    \frac{1}{\sigma_{i+1}}
    \right)
    a_{L,M}^{(i)}
    W_n^{(i)}
    Gx_{n,j},
\end{equation}
and the flux jump is
\begin{equation}
    h_{p,q}^{(i)}
    =
    -\frac{\sigma_i-\sigma_{i+1}}{R_i^2}
    a_{L,M}^{(i)}
    V_n^{(i)}
    \chi_{pnL}
    Gx_{n,j}.
\end{equation}

Substituting these expressions into Eq.~\eqref{eq:greenresult}, the coefficient multiplying $a_{L,M}^{(i)}x_{n,j}$ gives the internal interface spectral matrix element.

Define the conductivity difference
\begin{equation}
    \Delta\sigma_i
    =
    \sigma_i-\sigma_{i+1}.
\end{equation}

Using the identity
\begin{equation}
    \frac{1}{\sigma_i}
    -
    \frac{1}{\sigma_{i+1}}
    =
    -\frac{\Delta\sigma_i}
    {\sigma_i\sigma_{i+1}},
\end{equation}
we obtain
\begin{equation}
    \begin{aligned}
    [\mathbf K_{L,M}^{(i)}]_{(p,q),(n,j)}
    &=
    -\frac{\Delta\sigma_i}{R_N^2}
    G_{pq,LM,nj}\\
    &\quad\times
    \left[
    \frac{R_i^2\widehat W_p^{(i)}W_n^{(i)}}
    {\sigma_i\sigma_{i+1}}
    +
    \chi_{pnL}
    \widehat V_p^{(i)}V_n^{(i)}
    \right],
    \qquad i<N.
    \end{aligned}
    \label{eq:Kinternal}
\end{equation}

This expression contains two distinct contributions. The first term originates from the potential jump across the internal interface, whereas the second term originates from the weighted normal derivative jump.

In particular, the explicit factor $\Delta\sigma_i$ indicates that an internal interface with identical conductivities on both sides produces no direct first-order contribution.

\subsubsection{The Outer Boundary Spectral Matrix}

The outer boundary requires a separate expression because there is no conductive region outside the scalp.

From the projected outer flux condition,
\begin{equation}
    h_{p,q}^{(N)}
    =
    -\frac{\sigma_N}{R_N^2}
    \sum_{L,M,n,j}
    a_{L,M}^{(N)}
    \lambda_n
    \chi_{pnL}
    G_{pq,LM,nj}
    x_{n,j},
\end{equation}
and the outer contribution in Eq.~\eqref{eq:greenresult}, we directly obtain
\begin{equation}
    [\mathbf K_{L,M}^{(N)}]_{(p,q),(n,j)}
    =
    -\frac{\sigma_N}{R_N^2}
    \widehat V_p^{(N)}
    \lambda_n
    \chi_{pnL}
    G_{pq,LM,nj}.
    \label{eq:Kouter}
\end{equation}

It is important to treat the outer boundary separately rather than substituting zero conductivity for $\sigma_{i+1}$ in the internal interface expression.

\subsubsection{Unified Representation of the Spectral Matrix}

To obtain a unified expression for all interfaces, we introduce two radial factors.

For internal interfaces $i<N$, define
\begin{equation}
    \mathcal R_{pn}^{(i)}
    =
    \frac{R_i^2\widehat W_p^{(i)}W_n^{(i)}}
    {\sigma_i\sigma_{i+1}},
    \qquad
    \mathcal S_{pn}^{(i)}
    =
    \widehat V_p^{(i)}V_n^{(i)}.
\end{equation}

For the outer boundary, define
\begin{equation}
    \mathcal R_{pn}^{(N)}=0,
    \qquad
    \mathcal S_{pn}^{(N)}
    =
    \widehat V_p^{(N)}\lambda_n,
    \qquad
    \Delta\sigma_N=\sigma_N.
\end{equation}

With these definitions, the spectral matrix elements for all interfaces can be expressed in a single form:
\begin{equation}
    [\mathbf K_{L,M}^{(i)}]_{(p,q),(n,j)}
    =
    -\frac{\Delta\sigma_i}{R_N^2}
    \left(
    \mathcal R_{pn}^{(i)}
    +
    \chi_{pnL}\mathcal S_{pn}^{(i)}
    \right)
    G_{pq,LM,nj}.
    \label{eq:Kunified}
\end{equation}

This unified representation separates the spectral matrix into three components: the conductivity contrast, the radial propagation responses, and the angular coupling determined by the Gaunt integral.

\subsubsection{The Complete First-Order Spectral Mapping}

Finally, we combine the contributions from all interfaces and all geometric perturbation modes.

By linearity with respect to both the source coefficients and the interface displacement functions, the first-order scalp coefficient can be written as
\begin{equation}
    y_{1,p,q}
    =
    \sum_{i=1}^{N}
    \sum_{L,M,n,j}
    a_{L,M}^{(i)}
    [\mathbf K_{L,M}^{(i)}]_{(p,q),(n,j)}
    x_{n,j}.
\end{equation}

In matrix form, the first-order spectral mapping is therefore
\begin{equation}
    \mathbf T_1
    =
    \sum_{i=1}^{N}
    \sum_{L,M}
    a_{L,M}^{(i)}
    \mathbf K_{L,M}^{(i)}.
\end{equation}

Combining this result with the reference spherical model, whose spectral mapping is
\begin{equation}
    \mathbf T_0
    =
    \operatorname{diag}_{n\geq1}
    \left(
    \lambda_n\mathbf I_{2n+1}
    \right),
\end{equation}
we obtain the final first-order analytical spectral mapping:
\begin{equation}
    \mathbf T_\varepsilon
    =
    \mathbf T_0
    +
    \varepsilon\mathbf T_1
    +
    O(\varepsilon^2),
    \qquad
    \mathbf T_1
    =
    \sum_{i=1}^{N}
    \sum_{L,M}
    a_{L,M}^{(i)}
    \mathbf K_{L,M}^{(i)}.
    \label{eq:final}
\end{equation}

Equations~\eqref{eq:transfer}, \eqref{eq:H}, \eqref{eq:lambda}, \eqref{eq:Z}, \eqref{eq:gaunt}, and \eqref{eq:Kunified} specify every matrix element in terms of the reference radii, conductivities, source radius, and geometric perturbation coefficients.

Consequently, the first-order spectral mapping can be evaluated directly from the reference spherical model and the prescribed interface geometry, without solving the forward problem again on each deformed head geometry.

\subsection{Remainder and Analytical Consistency Checks}
\label{subsec:remainder_consistency}

In the preceding sections, we derived the first-order analytical spectral mapping associated with small geometrical perturbations of the tissue interfaces. We now establish the mathematical validity of this first-order expansion and examine several analytical consistency properties of the resulting spectral matrix.

\subsubsection{Regularity and the Second-Order Remainder}

For fixed smooth interface displacement functions $f_i$, we choose a smooth displacement field $\boldsymbol\xi$ that satisfies
\begin{equation}
    \boldsymbol\xi|_{\Gamma_i}
    =
    f_i\mathbf e_r,
\end{equation}
and vanishes in a neighborhood of the source region $B_a$.

For sufficiently small $|\varepsilon|$, the mapping
\begin{equation}
    \Phi_\varepsilon
    =
    \operatorname{Id}
    +
    \varepsilon\boldsymbol\xi
\end{equation}
is a diffeomorphism that maps each reference region onto its corresponding perturbed region.

We use this mapping to transform the perturbed transmission problem onto the fixed reference domain. Let
\begin{equation}
    F_\varepsilon
    =
    I+\varepsilon D\boldsymbol\xi
\end{equation}
denote the Jacobian matrix of the transformation.

After pulling the weak formulation back to the reference domain, the corresponding bilinear form becomes
\begin{equation}
    \begin{aligned}
    a_\varepsilon(U,\varphi)
    =
    \int_{\Omega_0}
    \sigma_0
    \nabla U^\top
    \left[
    \det F_\varepsilon
    F_\varepsilon^{-1}
    F_\varepsilon^{-\top}
    \right]
    \nabla\varphi
    \,\mathrm dV.
    \end{aligned}
\end{equation}

The right-hand side of the weak formulation remains unchanged because the displacement field vanishes in a neighborhood of the source region.

We consider the problem on the fixed quotient space
\begin{equation}
    H^1(\Omega_0)/\mathbb R,
\end{equation}
which removes the arbitrary additive constant associated with the Neumann problem.

For sufficiently small $|\varepsilon|$, the transformed bilinear form remains uniformly coercive on this space. Furthermore, its dependence on $\varepsilon$ is analytic in the operator norm.

Consequently, the inverse solution operator is also analytic in $\varepsilon$ in a neighborhood of $\varepsilon=0$. This follows from the Neumann series expansion of the inverse operator around the reference problem.

The scalp angular trace, after removing its mean, defines a bounded mapping into $L^2(\mathbb S^2)$. Therefore, the first-order expansion of the scalp observation satisfies
\begin{equation}
    \mathbf T_\varepsilon
    =
    \mathbf T_0
    +
    \varepsilon\mathbf T_1
    +
    O(\varepsilon^2).
\end{equation}

More precisely, the remainder is an absolute $O(\varepsilon^2)$ remainder in the operator norm for the mapping from $L^2(B_a)^3$ into the zero-mean scalp observation space. The same conclusion holds for its orthonormal spectral representation.

It is important to distinguish the Eulerian shape derivative used in the preceding derivations from the derivative obtained after pulling the problem back to the reference domain.

Let $\dot u$ denote the derivative of the pulled-back potential. The two derivatives are related by
\begin{equation}
    \dot u
    =
    u_1
    +
    \boldsymbol\xi\cdot\nabla u_0.
\end{equation}

Thus, the Eulerian derivative $u_1$ used in Sections~\ref{subsec:first_order_transmission}--\ref{sec:matrix} is not identical to the material derivative of the pulled-back solution.

The smoothness of the reference solution near the interfaces permits the one-sided transmission identities used in the shape derivative calculations.

Finally, the $O(\varepsilon^2)$ estimate is an absolute error bound. It does not imply a uniform relative error bound for individual spectral matrix entries, particularly those associated with high-degree modes or entries whose reference values are close to zero.

\subsubsection{Homogeneous Sphere as a Special Case}

We first examine the homogeneous sphere model, corresponding to $N=1$.

In this case, the transfer matrix reduces to the identity matrix, and the outer boundary condition gives
\begin{equation}
    d_n=n.
\end{equation}

The auxiliary field evaluated at the outer boundary satisfies
\begin{equation}
    Z_p(R_N)
    =
    \frac{R_N}{\sigma p}.
\end{equation}

Substituting these expressions into the reference spectral coefficient and the outer interface spectral matrix gives
\begin{equation}
    \lambda_n
    =
    \frac{
    a^{n+1/2}
    }{
    \sigma\sqrt n R_N^{n+1}
    },
\end{equation}
and
\begin{equation}
    [\mathbf K_{L,M}^{(1)}]_{(p,q),(n,j)}
    =
    -\frac{\lambda_n}{pR_N}
    \chi_{pnL}
    G_{pq,LM,nj}.
\end{equation}

These expressions recover the first-order spectral mapping for a homogeneous spherical conductor.

We further consider a constant outer boundary displacement
\begin{equation}
    f_N=c.
\end{equation}

A constant displacement preserves spherical symmetry. Therefore, no coupling between different spherical harmonic degrees is introduced.

For this case, the first-order scalp observation becomes
\begin{equation}
    y_{1,n,j}
    =
    -\frac{(n+1)c}{R_N}
    \lambda_n x_{n,j}.
\end{equation}

This result agrees with the direct differentiation of the homogeneous spherical solution with respect to the outer radius.

\subsubsection{Consistency at an Internal Interface with Identical Conductivities}

We next consider an internal interface satisfying
\begin{equation}
    \sigma_i=\sigma_{i+1}.
\end{equation}

In this case,
\begin{equation}
    \Delta\sigma_i=0.
\end{equation}

According to the internal interface spectral matrix derived in Eq.~\eqref{eq:Kinternal},
\begin{equation}
    \mathbf K_{L,M}^{(i)}=\mathbf 0.
\end{equation}

This result is physically consistent. When the conductivities on both sides of an interface are identical, the interface does not represent a physical material boundary. Its geometrical displacement therefore cannot produce a direct change in the electrical propagation.

Such an interface can be regarded as a virtual interface within a homogeneous conductive region.

\subsubsection{Constant Interface Displacements and Radius Sensitivity}

More generally, consider constant displacements of all interfaces:
\begin{equation}
    f_i(\omega)=c_i.
\end{equation}

These displacements preserve the concentric spherical geometry. The perturbed model therefore remains a multilayer spherical model, with modified interface radii
\begin{equation}
    R_{i,\varepsilon}
    =
    R_i+\varepsilon c_i.
\end{equation}

In this special case, the first-order spectral correction must agree with the derivative of the reference spectral matrix with respect to the corresponding interface radii.

By uniqueness of the differentiated transmission problem, we obtain
\begin{equation}
    \mathbf T_1
    =
    \sum_{i=1}^{N}
    c_i
    \frac{\partial\mathbf T_0}{\partial R_i}.
\end{equation}

This identity provides an additional analytical consistency condition for the derived spectral matrix.

It also establishes a direct connection between the general geometrical perturbation theory and the parameter sensitivity of the concentric multilayer spherical model.

\subsubsection{Angular Selection Rules and Spectral Truncation}

Finally, we examine the angular selection rules associated with the Gaunt integral.

Recall that the first-order spectral matrix elements contain
\begin{equation}
    G_{pq,LM,nj}
    =
    \int_{\mathbb S^2}
    Y_{p,q}Y_{L,M}Y_{n,j}\,\mathrm d\omega.
\end{equation}

The Gaunt integral vanishes unless the following conditions are satisfied:
\begin{equation}
    |n-L|\leq p\leq n+L,
\end{equation}
and
\begin{equation}
    p+n+L
    \quad\text{is even}.
\end{equation}

Additional angular selection rules depend on the adopted real spherical harmonic convention.

For example, consider a source mode with degree $n=4$. The geometrical perturbation degree $L$ determines the possible output degrees as follows:

\begin{align}
    L=0 &: \quad p=4,\\
    L=1 &: \quad p=3,5,\\
    L=2 &: \quad p=2,4,6,\\
    L=3 &: \quad p=1,3,5,7,\\
    L=4 &: \quad p=2,4,6,8.
\end{align}

The degree-zero output mode is excluded from the nonconstant scalp observation space.

These conditions are necessary selection rules. They do not guarantee that the corresponding Gaunt integral or the radial coupling coefficient is nonzero.

Suppose the geometrical perturbation contains spherical harmonic degrees no higher than $L_{\max}$, and the source expansion is truncated at degree $n_{\max}$. Then
\begin{equation}
    |p-n|>L_{\max}
    \quad\Longrightarrow\quad
    [\mathbf T_1]_{(p,q),(n,j)}=0.
\end{equation}

Consequently, when the spectral matrix is organized into blocks according to spherical harmonic degree, its first-order correction has a block-banded structure.

In particular, choosing
\begin{equation}
    p_{\max}
    \geq
    n_{\max}+L_{\max}
\end{equation}
retains all possible first-order nonconstant output modes generated by the specified source and geometry bandlimits.

This truncation concerns the spatial spherical harmonic representation. It is not an approximation in temporal frequency.

\subsubsection{Concluding Remarks}

The preceding results establish the mathematical consistency of the first-order spectral mapping under smooth, sufficiently small geometrical perturbations.

The homogeneous sphere limit recovers the expected analytical expressions. Internal interfaces with identical conductivities produce no direct geometrical contribution, while constant interface displacements reproduce the sensitivity of the reference spherical spectral matrix to changes in interface radii.

Furthermore, the Gaunt integral imposes explicit angular selection rules, leading to a block-banded structure of the first-order spectral correction for geometrical perturbations with finite spherical harmonic bandwidth.

Together, these results complete the analytical derivation of the first-order spectral mapping between the brain source coefficients and the scalp potential coefficients.

% !TeX root = main.tex

\section{Conclusion}
\label{sec:conclusion}

In this work, we developed an analytical framework to characterize the relationship between brain source activity and scalp electric potentials in electroencephalography (EEG). Since the propagation of electrical activity through the head is influenced by both tissue geometry and electrical conductivity, understanding their effects is important for interpreting scalp observations and relating them to underlying brain activity. Our objective was to establish an analytical representation that directly connects these physical parameters to the spectral mapping between source and observation fields.

We first characterized the null space of the EEG forward operator and established the corresponding observable source space. This allowed us to construct an orthonormal basis for the observable component of the primary current, excluding source components that produce no scalp observations. Based on this basis, we formulated the forward propagation problem as a spectral mapping between the brain source coefficients and the scalp potential coefficients. For the reference concentric multilayer spherical model, the spherical symmetry leads to a diagonal spectral mapping matrix, whose coefficients are determined by the radial responses of the different tissue compartments. We then introduced independent geometrical perturbations to the tissue interfaces and derived the corresponding first-order transmission conditions. By projecting these conditions onto the spherical harmonic basis and applying Green's second identity with an auxiliary harmonic field, we obtained an explicit analytical expression for the first-order spectral correction.

The resulting spectral mapping is expressed as
\begin{equation}
    \mathbf T_\varepsilon
    =
    \mathbf T_0
    +
    \varepsilon\mathbf T_1
    +
    O(\varepsilon^2),
    \qquad
    \mathbf T_1
    =
    \sum_{i=1}^{N}
    \sum_{L,M}
    a_{L,M}^{(i)}
    \mathbf K_{L,M}^{(i)}.
\end{equation}
Here, $\mathbf T_0$ describes the spectral mapping of the reference concentric multilayer spherical model, while $\mathbf T_1$ characterizes the first-order changes induced by geometrical perturbations. Each matrix element of $\mathbf K_{L,M}^{(i)}$ is determined explicitly by the conductivity contrast across the corresponding interface, the radial propagation responses, and the angular coupling coefficients given by Gaunt integrals. This representation reveals how geometrical perturbations introduce coupling between different spherical harmonic modes. It also establishes a direct quantitative relationship between the interface geometry, tissue conductivities, and the resulting spectral mapping.

The present framework provides an analytical basis for investigating how head geometry and tissue conductivity affect the propagation of brain electrical activity to the scalp. Unlike approaches that only calculate the scalp potential for a particular head configuration, the derived spectral representation makes it possible to examine how changes in physical parameters modify individual spectral components and the coupling structure between source and observation modes. Several aspects remain to be investigated. First, the current derivation is based on a first-order approximation and therefore assumes sufficiently small and smooth geometrical perturbations. Higher-order corrections may be required for larger deviations from the reference spherical geometry. Second, numerical experiments using realistic head models are needed to evaluate the accuracy and applicability of the analytical approximation under anatomically relevant conditions. Finally, extending the framework to statistical descriptions of inter-subject anatomical variability may provide a basis for studying how differences in head geometry and tissue properties contribute to the variability of scalp EEG observations.
\bibliographystyle{plain}
\bibliography{references}
\end{document}